\documentclass[runningheads]{llncs}

\usepackage[T1]{fontenc}
\usepackage{newtxtext}
\usepackage[varvw]{newtxmath}
\usepackage{graphicx}
\usepackage{gensymb}
\usepackage{booktabs}
\usepackage{rotating}
\usepackage{pifont}
\usepackage{amsmath}
\usepackage{algorithm}
\usepackage{algpseudocode}
\usepackage{enumitem}

\usepackage{hyperref}

\begin{document}

\title{The NullSpace Attack: Adversarial Perturbations Hiding in Error Codes, a Cryptographic Defense, and a Case Study on Spacecraft Systems}

\titlerunning{The NullSpace Attack}

\author{Jude Ramanan\inst{1}\orcidID{0009-0006-7056-1075}}
\authorrunning{Ramanan}
\institute{Colgate University, Hamilton NY 13346, USA
\\
\email{jramanan@colgate.edu}}

\maketitle

\begin{abstract}

It is an established practice in cyber-physical systems such as satellites to couple AI-based classifiers with error codes on communication links. The naive conjecture is that the code's integrity check, which can identify modifications that push a message outside the codespace, helps protect the ML models from adversarial attacks. We show that this is not only false, but that the algebraic structure of the codes can in fact guide an adversary. We introduce the NullSpace attack, a class of adversarial perturbations generated from a modified Projected Gradient Descent (PGD) algorithm that preserves mathematical properties, such as lying in the null space of a parity-check matrix. This allows attackers to perform adversarial attacks while passing syndrome verification. We prove that any combination of static linear integrity functions, public or hidden, is vulnerable. To address this, we propose a defense which we call Adversarial-ML-Resistant Channel Coding (AMRCC), a keyed cryptographic interleaver leveraging a Fisher-Yates shuffle that sits between quantization and encoding. Security of the detector’s decision reduces to its robustness to random bit flips and to pseudorandom function (PRF) indistinguishability. We empirically demonstrate the attack, defense, and key-randomized certified robustness on simulated satellite downlinks and low-Earth-orbit (LEO) federated learning constellations with experiments using NASA's SMAP/MSL models and datasets and ETSI standardized DVB-S2 LDPC codes. Against attackers who do not see the frame, results show that AMRCC reduces success at equal information weight from 100\% to less than 5\% on 46 of 50 evaluated anomaly-configuration cells with zero link-budget overhead.

\end{abstract}

\section{Introduction}

Modern spacecraft systems, a subgroup of cyber-physical systems (CPS), increasingly incorporate Artificial Intelligence (AI) and Machine Learning (ML) solutions to monitor telemetry and detect anomalies. For example, the National Aeronautics and Space Administration Jet Propulsion Laboratory (NASA JPL) developed a Long Short-Term Memory (LSTM) model using data from the Soil Moisture Active Passive (SMAP) satellite and the Mars Science Laboratory (MSL) rover Curiosity~\cite{hundman2018detecting}. Such telemetry is sent over radio-frequency (RF) links either to AI watchdogs on the ground, or in between satellites in a constellation network. Many of these links use Low-Density Parity-Check (LDPC) error codes, standardized in the European Telecommunications Standards Institute Digital Video Broadcasting Second Generation Satellite standards (ETSI EN 302 307 DVB-S2)~\cite{standard2014digital} and Consultative Committee for Space Data Systems Blue Book (CCSDS 131.0-B-3)~\cite{ccsds1310b3} to detect errors in transit from sources such as RF interference or transceiver faults. These are two mature technologies that have operated alongside each other for years.

A naive conjecture is that because the LDPC code syndrome verification detects perturbations outside the codespace, it can serve as a secondary defense against adversarial perturbations. We show not only that this is false, but that the public algebraic structure of the codes actively guides the attacker. Because the codespace $\mathcal{C}$ is equal to the nullspace of the public parity check matrix, $\mathcal{N}(H)$, it is computable as a $k$-dimensional subspace of $\mathbb{F}_2^n$ where an $[n,k]$ code maps $k$ information bits to an $n$-bit codeword. This is an attack surface where perturbations inside of the null space are invisible to syndrome verification. We call this the NullSpace Attack. The malleability of linear checksums is well known, dating back to the 2001 compromise of the Wired Equivalent Privacy (WEP) standard~\cite{borisov2001intercepting}, so our goal is to illustrate a new instantiation and show how this malleability can lead to AML attacks when a syndrome check is the primary mechanism for integrity.

Space systems, in particular low-Earth orbit (LEO) satellite communication (SATCOM) links, have been noted for major risks and vulnerabilities in recent years by organizations such as the Australian Signals Directorate (ASD)~\cite{ogl}. Furthermore, we have seen high-value satellite networks exploited, notably the disruption of the Viasat KA-SAT network by Russian nation state actors in the hours leading up to their 2022 invasion of Ukraine~\cite{kazi2025invisible}. 

The use of error codes as an integrity boundary is widespread in satellite systems, and has resulted in high amounts of scrutiny in recent years. In 2025, Zhang et al. scanned 39 geostationary satellites, finding that half sent sensitive information as unencrypted IP traffic~\cite{zhang2025don}. Furthermore, the Finnish Reaktor Hello World CubeSat nanosatellite encrypted command channels but not telemetry~\cite{lukin2020hacking}. Although the CCSDS Space Data Link Security (SDLS) protocol standardizes authenticated encryption~\cite{sdls}, it is optional, with many existing deployed satellites and commercial constellations not using it~\cite{pavur2020tale,zhang2025don}. On these links, the code's syndrome check is the primary integrity mechanism, and our work is based on this reality.

Our offensive contributions include baseline demonstrations on SMAP/MSL models showing that AI watchdogs are indeed vulnerable to adversarial attacks, a modification to the Projected Gradient Descent (PGD) algorithm which constrains perturbations to $\mathcal{N}(H)$, a theorem stating that even if there were a secret linear check $H' \in \mathbb{F}_2^{m' \times n}$, it would be recoverable from $n$ chosen inputs, and an argument that a stacked defense $[H;H']$ can still be bypassed. This means that any combination of static public or private linear codes remains vulnerable. In terms of defense, we introduce a solution, Adversarial-ML-Resistant Channel Coding (AMRCC), placed between quantization and LDPC encoding, so that the LDPC codec need not be modified. We provide a security game proof reducing to the detector’s robustness to random bit flips and PRF indistinguishability, extended to adversaries that observe transmitted frames, a code-smoothing certified-robustness theorem in Hamming-weight norm (a key-randomized analogue of Cohen-Rosenfeld-Kolter randomized smoothing) showing robustness to a bounded number of changes, experiments showing that keystream biases degrade security only to a limited extent against key-blind adversaries (although a cryptographic PRF is still required), and a hybrid-dimension theorem quantifying how the keyed permutation reduces adversarial energy by a factor on the order of $(k/d_{\texttt{adv}})$ where $k$ is the number of message bits and $d_{\texttt{adv}}$ is the number of directions for which the detector is sensitive. Finally, we extend this to a case study of federated learning over LEO constellations, showing that AMRCC both composes with Byzantine-robust aggregation, and extends coordinate median robustness past the $B < M/2$ limit, where $B$ of the $M$ inter-satellite links are compromised, the point where an honest majority does not control the median.

The key underlying observation is that any linear code creates a high-dimensional subspace where perturbations are invisible, an attack surface exploitable with only minor tweaks to the well known PGD algorithm. Our defense breaks this linearity, at least from the adversary’s perspective, before encoding, so that no change is needed to the channel standards or codecs.

All code and experiments are open-source and available at:

\href{https://github.com/ramananj34/SecureSpace}{https://github.com/ramananj34/SecureSpace}.

\section{Related Work}

\subsubsection{Adversarial Machine Learning (AML)}

Goodfellow et al.~\cite{goodfellow2014explaining} introduced the Fast Gradient Sign Method (FGSM), the foundation of Madry et al.'s~\cite{madry2017towards} Projected Gradient Descent (PGD) algorithm that generates adversarial examples. Stronger and query-based methods exist, such as Carlini-Wagner~\cite{carlini2017towards}, Momentum-Iterative FGSM~\cite{dong2018boosting}, and the Square attack~\cite{andriushchenko2020square}, the latter two we employ. Attacks specifically on time-series models exist~\cite{fawaz2019adversarial,mode2020adversarial}, including attacks on SMAP/MSL telemetry anomaly detectors~\cite{tariq2022towards}, but not on Hundman et al.'s detector~\cite{hundman2018detecting}. To the best of our knowledge, the AML domain in space has otherwise only been researched in taxonomies and flight software~\cite{thummala2024adversarial}, and never through error-coded links, a gap we fill. In fact, Shigol et al.~\cite{shigolrisk} in 2026 claimed telemetry-based fault detection was one of the most vulnerable areas.

\subsubsection{Zero-Dynamics Attacks in Cyber-Physical Systems}

Stealthy attacks are an established area of research in the CPS literature. This thread, however, is more focused on keeping a constraint statistically normal rather than just bounded~\cite{liu2011false,mo2009secure,erba2020constrained}. Pasqualetti et al.~\cite{pasqualetti2013attack} and Teixeira et al.~\cite{teixeira2015secure} formalized the ``zero-dynamics'' attack, specifically looking at the null space of a system's input-output maps. Our NullSpace attack is a coding theoretic version of this, and mirrors Liu et al.'s injection into the column space of a measurement matrix~\cite{liu2011false}, here the code's generator matrix. There are key differences, however, as classical zero-dynamic attacks target the invariant zeros of a physical plant, the system being monitored and defended, while we target the kernel of an error code, a system added for reliability. Furthermore, traditional zero-dynamic attacks target a linear model-based detector with a closed form equation, whereas we target an AI model-based learned representation while attempting to satisfy a strict algebraic structure. In terms of defenses, the established approach is to use codes or watermarks at the sensor channels~\cite{miao2016coding,mo2015physical,griffioen2020moving}. Our linearity theorem, however, argues that in this context, static linear sensor coding is insufficient (Miao et al. accordingly use time-varying coding matrices~\cite{miao2016coding}, while AMRCC re-draws its transform every frame from a PRF), and because physical watermarks aren't an option when one can't control plant inputs, the AMRCC primitive is needed. 

\subsubsection{Coding-Theoretic Defenses and Cryptography}

Error codes have been proposed to help improve classifier output integrity robustness~\cite{verma2019error}, but fail against adaptive attacks~\cite{zhang2020challenging}. We, however, look at input integrity. Our AMRCC defense is related to code-based cryptography, which is based on the NP-hardness of syndrome decoding for general linear codes~\cite{berlekamp1978inherent}. The canonical example was McEliece~\cite{mceliece1978public} hiding a Goppa code with a secret permutation. Niederreiter~\cite{niederreiter1986knapsack} extended this idea using a similar underlying code, but represented through a parity check matrix. This serves as the foundation of our cryptographic approach, targeting integrity rather than confidentiality, and using a per-frame symmetric key rather than a public key. Furthermore, because we reduce to PRG indistinguishability, we do not face the distinguisher~\cite{faugere2013distinguisher} and key-recovery~\cite{guo2016key} attacks that threaten Goppa or Moderate-Density Parity-Check (MDPC) McEliece variants. Secret interleaving has been used at the physical layer for confidentiality against eavesdroppers~\cite{asif2011secure}, but not for adversarial-ML integrity.

Private key schemes, such as Rao-Nam~\cite{rao1986private}, did use a code with a fixed secret permutation, but were found vulnerable against chosen plaintext attacks~\cite{struik1987rao}. Our AMRCC addresses this by generating a different permutation each frame, meaning that additional queries give the adversary negligible information about $\pi_{t^*}$, the permutation for an unqueried frame $t^*$ (Theorem~\ref{thm:permrechad}). Secondly, while keyed input transformations have been suggested as an AML defense for image classifiers~\cite{aprilpyone2021block}, they required retraining. AMRCC inverts the permutation before giving it to the detector, so it requires no modifications to the detector.

\subsubsection{Certified Robustness and Randomized Smoothing}

Certified robustness is a mathematical guarantee that no attack within a certain budget can change a model's output, or that a defense is indeed robust to any arbitrary reasonable attack. For nonlinear networks, randomized smoothing is used, building a new classifier on the existing classifier averaged over random noise. This is best known from Cohen et al.~\cite{cohen2019certified} who certified an $L_2$ euclidean distance radius by averaging a base classifier over Gaussian input noise. Discrete versions instead use randomized ablation~\cite{levine2020robustness}, or the Hamming-distance scheme of Lee et al.~\cite{lee2019tight}, later generalized by Bojchevski et al.~\cite{bojchevski2020efficient}. We use this Hamming-distance threat model, but instead of injected noise for the smoothing distribution, we use the keyed permutation that is already present for security. This is an information-preserving permutation, not a deletion, meaning that there is no accuracy loss. 

\subsubsection{Byzantine-Robust Federated Learning}

Aggregators such as Krum~\cite{blanchard2017machine} and coordinate wise median or trimmed mean~\cite{yin2018byzantine} provide federated learning robustness with a Byzantine minority of compromised participants ($B < M/2$). Federated learning poison attacks~\cite{fang2020local} have been addressed with coding-based schemes~\cite{chen2018draco}, but for compromised participant security, not for man-in-the-middle (MitM) attacks, a different vector. Our AMRCC composes with these systems to defend the inter-satellite links, notably, extending the coordinate median threshold past $B<M/2$ against compromised links (compromised participants are still bounded by $B<M/2$). While federated learning over inter-satellite links has been studied for training efficiency~\cite{razmi2022board}, it has not been studied in terms of security against link adversaries.

\subsubsection{Satellite and Spacecraft Security}

Outer space is known for its underdeveloped cybersecurity posture. In addition to the aforementioned work of Zhang et al.~\cite{zhang2025don}, Pavur et al.~\cite{pavur2020tale} demonstrated that eavesdropping was possible on unencrypted downlinks while Willbold et al.~\cite{willbold2023space} found several software vulnerabilities, in particular with VSAT~\cite{willbold2024vsaster}. The CCSDS Space Data Link Security protocol~\cite{sdls} standardizes encryption, but is optional, and many existing and planned commercial constellations do not employ it.

\section{Threat Model}

We consider three different adversaries. $\mathcal{A}_1$ injects RF perturbations on a link, so that any codeword $c$ becomes $c' = c + \delta$ for an adversarially controlled perturbation $\delta \in \mathbb{F}_2^n$. $\mathcal{A}_1$ works at the bit level using techniques such as signal overshadowing~\cite{popper2011investigation}, where flipping more bits represents a higher cost. $\mathcal{A}_2$ can also perform MitM attacks, but controls a node on the ground path between the demodulator and AI watchdog, meaning it can decode, modify, and re-emit frames. If $\mathcal{A}_1$ or $\mathcal{A}_2$ need to see the bits to flip them, we call them \textbf{frame-observing}, meaning they can see $c_t$ before choosing $\delta$, as opposed to \textbf{frame-blind}. Finally, $\mathcal{A}_3$ exists in the federated learning network and can control $B$ of the $M$ inter-satellite links (ISLs), perturbing gradient updates in the same MitM manner as $\mathcal{A}_2$. The satellites themselves are not compromised.

In our NASA deployment model, each 32,400 bit message of each LDPC frame contains the quantized telemetry stream for 40 channel windows, each containing 100 time steps of telemetry features. The command features of each channel are not transmitted, as they are already present at the ground station. The adversary's perturbations thus only affect the transmitted telemetry and header, and the commands are not touched. 

We follow Kerckhoffs's principle, and assume the adversary knows the parity-check matrix $H$ (which is publicly standardized), the detector architecture and weights (thus a whitebox model), and the quantization scheme $\mathcal{Q}$. The only information the adversary does not know is the shared secret key $K$ that is used to derive the per-frame permutation $\pi_t$. This is a standard assumption, as COMSEC keys are oftentimes generated pre-deployment and stored in Hardware Security Modules (HSMs) on the satellite and ground station.

$\mathcal{A}_1$ and $\mathcal{A}_2$ share the goal of making the detector miss a real anomaly, so ground operators are not notified of errors such as malfunctions or environmental changes. $\mathcal{A}_3$  wishes to perform federated poisoning, compromising a distributed model being trained. 

We consider all types of denial of service out of scope.

\section{Mathematical Preliminaries and Notation}

\subsubsection{Algebraic Spaces}

$\mathbb{F}_2=\{0,1\}$, and $\mathbb{F}_2^n$ extends this to binary streams of length $n$ bits. A bit stream $c \in \mathbb{F}_2^n$ possesses a Hamming Weight, denoted by $||c||_0$. Two bit streams $c_1,c_2 \in \mathbb{F}_2^n$ have a Hamming Distance, denoted by $d_H(c_1,c_2)=||c_1 \oplus c_2||_0$. For a given distance $w \in \mathbb{Z}^{\geq 0}$, $c \in \mathbb{F}_2^n$ creates a Hamming Sphere $\mathcal{B}_w(c) = \{c' \in \mathbb{F}_2^n:d_H(c,c')=w\}$. By convention, $\mathcal{B}_w = \mathcal{B}_w(0)$.

$\mathcal{S}_n$ is the symmetric group on $n$ elements. So for a $\pi \in \mathcal{S}_n$ and a $c \in \mathbb{F}_2^n$, $(\pi \cdot c)_i=c_{\pi(i)}$. Thus, by convention, if there was also a $\pi_2 \in \mathcal{S}_n$, then $\pi \cdot (\pi_2 \cdot c) = (\pi_2 \circ \pi) \cdot c$. Furthermore, for a perturbation $\delta \in \mathbb{F}_2^n$, because $(\pi^{-1} \cdot \delta )_i = \delta_{\pi^{-1}(i)}$, we see $\texttt{supp}(\pi^{-1} \cdot \delta)=\pi (\texttt{supp}(\delta))$, where $\texttt{supp}$ is the support of a vector, given by $\texttt{supp}(\delta)=\{i:\delta_i=1\}$.

\subsubsection{Coding Theory}

A binary linear code, denoted by $[n,k]$ with $k$ information bits and $n$ total bits is $\mathcal{C} = \mathcal{N}(H) = \{c \in \mathbb{F}_2^n:Hc=0\}$ for a parity-check matrix $H \in \mathbb{F}_2^{(n-k) \times n}$. We denote a message $m \in \mathbb{F}_2^k$ and a codeword $c \in \mathbb{F}_2^n$. Thus, for our generator, $G_{\texttt{LDPC}} \in \mathbb{F}_2^{n \times k}$, $c = G_{\texttt{LDPC}}m$. In systematic form, we let $G_{\texttt{LDPC}}=[I_k;P]$, meaning that the top $k$ rows are $I_k$ and the bottom $n-k$ rows connect how parity bits are generated with how they are checked, using $P \in \mathbb{F}_2^{(n-k) \times k}$. Thus, $c=(m, Pm)$, and $[P|I_{n-k}]$, which is row-equivalent to the standardized $H$ and so has the same null space, satisfies $[P|I_{n-k}]G_{\texttt{LDPC}}=0$. This also means that any $\delta \in \mathcal{N}(H)$ decomposes as $\delta = (\delta_{\texttt{info}}, P\delta_{\texttt{info}})$ where $||\delta||_0 = ||\delta_{\texttt{info}}||_0 + ||P\delta_{\texttt{info}}||_0 \geq ||\delta_{\texttt{info}}||_0$. DVB-S2 LDPC at a $1/2$ rate uses $n=64,800$, and $k=32,400$. We omit DVB-S2's outer Bose–Chaudhuri–Hocquenghem (BCH) code, which is also linear, so our attack and defense still apply with $k=32,208$.

\subsubsection{Quantization}

Quantization is an important step in digital signal processing (DSP), mapping continuous $d$ dimensional values to discrete ones. We call $\mathcal{Q}:\mathbb{R}^d \to \mathbb{F}_2^k$ a uniform $b$-bit quantizer (meaning each dimension is allotted $b$ bits) producing $k=b \times d$ bits. $\mathcal{Q}^{-1}$ thus dequantizes $k$ with error. Bit weights are $2^0 \Delta_{\texttt{LSB}}, ..., 2^{b-1} \Delta_{\texttt{LSB}}$, and $\Delta_{\texttt{MSB}}=2^{b-1}\Delta_{\texttt{LSB}}$. For SMAP and MSL, $b=8$ with the range $[-1,1]$, so $\Delta_{\texttt{LSB}}=2^{-7}$ and $\Delta_{\texttt{MSB}}=1$.

\subsubsection{Anomaly Detectors}

Our detector $f: \mathbb{R}^d \to \mathcal{Y}$, where $\mathcal{Y}$ is the binary decision after thresholding. Thus, $f_\texttt{score}: \mathbb{R}^d \to \mathbb{R}^{d_{\text{out}}}$ is the underlying continuous score that is fed into $f$. The Jacobian $J_{f_\texttt{score}}(x)$, where $x$ is an input to $f_\texttt{score}$, captures the local sensitivity of the score, or how small changes to $x$ change the output. The adversarial subspace $V_f(x)$ is the span of the top singular directions of $J_{f_\texttt{score}}(x)$, the directions that are most sensitive at $x$, and $\Pi_{V_f}$ is the orthogonal projector onto $V_f$. We then let $\Pi_\texttt{tel}$ be the orthogonal projector onto the telemetry coordinates which an adversary can perturb.

\subsubsection{Hamming Robustness}

Hamming robustness $\eta_w$ measures how often randomly flipping $w$ bits of an input changes the detector's classification. For an input $x \in \mathbb{F}_2^k$, we let $\eta_w(f, x) = \mathbb{P}_{\delta \sim \texttt{Unif}(\mathcal{B}_w)}[f(\mathcal{Q}^{-1}(x \oplus \delta)) \neq f(\mathcal{Q}^{-1}(x))]$, or the probability over a randomly chosen $w$ bit perturbation $\delta$, that the detector changes its decision. We denote $\eta_w(f) = \sup_{x} \eta_w(f,x)$. This is defined on the bit domain with XOR perturbation, which the receiver would face after the AMRCC integration. Because $x$ and $\delta$ are binary, XOR flips bits regardless of the value, so the dequantized perturbation is signed, as opposed to adding an unsigned $\mathcal{Q}^{-1}(\delta)$. Computing the supremum over all $x$ is not feasible, however, so we estimate $\eta_w(f,x)$ at each labeled anomaly in the held-out test files, and use their maximum as a lower bound on the supremum. We accordingly also give a form of our security bound that averages over the frames $x\sim\mathcal{X}$ the adversary targets (Theorem~\ref{thm:obs}), rather than taking a supremum.

\subsubsection{Pseudorandom Generators and Permutations}

Using our security parameter $\lambda$, ChaCha20 as a pseudorandom generator, and Fisher-Yates as a deterministic map from its output to a permutation, we denote $\texttt{PRG}: \{0,1\}^\lambda \times \mathbb{N} \to \mathcal{S}_k$ where $\texttt{PRG} = \texttt{FY} \circ \texttt{ChaCha20}$. PRG is not technically a pseudorandom permutation (PRP), which is fine because our theorems only rely on ChaCha20 PRG distinguishing advantage $\epsilon_\texttt{PRG}(\lambda)$ being negligible. We denote the per-frame permutation $\pi_t = \texttt{PRG}(K, t)$ for a frame counter $t$. 

Technically, since we are taking a keyed function of a counter, $(K,t) \to \texttt{ChaCha20}(K,t)$ is a pseudorandom function (PRF). $\epsilon_\texttt{PRG}(\lambda)$ still represents the distinguishing advantage against counters an adversary sees, and we use PRG notation for readability.

\subsubsection{Dimensionality}

For each channel window, $d = 100$ telemetry coordinates (one telemetry feature over 100 timesteps), quantized to $k = 800$ bits. Thus for each LDPC frame with 40 channel windows, $d_{\texttt{frame}} = 4,000$ telemetry coordinates and $k_\texttt{LDPC} = 32,400$ (400 bits of header). The detector, however, uses a $250$ timestep lookback, so its input dimension is $d_\texttt{LSTM}=6,250$ (250 timesteps each containing 25 features) for SMAP and $d_\texttt{LSTM}=13,750$ (250 timesteps each containing 55 features) for MSL. For both, only 250 are for telemetry (as there is one telemetry feature per timestep), and the rest are command features. We let $f$ denote the detector as a function of the transmitted telemetry coordinates, with fixed lookback history and command features. Separately, $d_{\texttt{adv|frame}} = \sum_{i=1}^{40}\texttt{tr}(\Pi_\texttt{tel}\,\Pi_{V_{f_i}})$ summed across the 40 channel detectors $f_i$ in each frame, which we will explain further in Theorem~\ref{thm:hybriddim}.

\section{Methodology}

\subsection{The NullSpace Attack}
\label{sec:attack}

\subsubsection{Constructing the Attack}

The adversary seeks to find a $\delta \in \mathbb{F}_2^n$, a small perturbation in the dequantized telemetry that is in $\mathcal{N}(H)$. Concretely, say $m_\texttt{in}=(\texttt{header},x_q^{(1)}, x_q^{(2)}, \ldots, x_q^{(40)}) \in \mathbb{F}_2^{32,400}$ is the full LDPC message, where $x_q^{(i)}=\mathcal{Q}(x^{(i)}) \in \mathbb{F}_2^{800}$, channel $i$'s window quantization. $\mathcal{A}$ chooses $\delta \in \mathbb{F}_2^n$ that satisfies $H\delta=0$ and when decoded produces a flipped-bit pattern $\delta_{\texttt{info}}=\texttt{info-extract}(\delta) \in \mathbb{F}_2^{32,400}$ applied to $m_{\texttt{in}}$ with a XOR. The per-channel slice $\delta_{\texttt{info}|i} \in \mathbb{F}_2^{800}$ affects detector $f_i$. So for channel $i$, the goal is to:
\[
\text{maximize}_{\delta \in \mathbb{F}_2^n} \quad L(f_{i,\texttt{score}}(\mathcal{Q}^{-1}(x_q^{(i)} \oplus \delta_{\texttt{info}|i})), y_i)
\]
\noindent subject to:
\[
H\delta = 0 \pmod2 \quad \text{and} \quad ||\mathcal{Q}^{-1}(x_q^{(i)} \oplus \delta_{\texttt{info}|i})- \mathcal{Q}^{-1}(x_q^{(i)})||_\infty \leq \epsilon
\]

\noindent where $y_i$ is channel $i$'s true label and $L$ is a differentiable surrogate loss on the score.

We are XORing before we dequantize rather than computing $x+\mathcal{Q}^{-1}(\delta)$, as this is what the receiver faces after AMRCC decoding. The per-coordinate budget means any single MSB flip gives $|| \cdot ||_\infty = \Delta_{\texttt{MSB}}=1$, so for any $\epsilon < \Delta_{\texttt{MSB}}$, the attacker is restricted to low-order flips, plus high-order flips offset by lower-order ones (for example, $127\to128$). This is an important restriction, and, as we will show, makes the attack difficult at small $\epsilon$. We also note here, and discuss later on, that the bit-budget Hamming weight and $L_\infty$ constraints are different. Our security guarantees are stated in bit-budget Hamming weight, and the empirical attacks are run under both. The algorithm is shown in full in Algorithm~\ref{alg:nullspacepgd}. In the algorithm, $x_q=x_q^{(i)}$, $\texttt{info-extract}$ is restricted to slice $i$, and $\texttt{Threshold}$ places its output on slice $i$'s information positions of a zero vector in $\mathbb{F}_2^n$.

\begin{algorithm}
    \caption{NullSpace PGD}
    \label{alg:nullspacepgd}
    \begin{algorithmic}[1]
        \State \textbf{Pre-process:} Basis $B_{\mathcal{N}}$ of $\mathcal{N}(H)$ and verify $HB_{\mathcal{N}}=0$ and $\mathrm{rank}(B_{\mathcal{N}})=k$.
        \State $\delta_0 \leftarrow 0$
        \For{$\ell=1,2,\ldots, T_{\texttt{iter}}$}
            \State $\alpha_\ell \leftarrow \alpha_{\texttt{init}}$
            \State $\delta_\texttt{info} \leftarrow \texttt{info-extract}(\delta_{\ell-1})$
            \State $z \leftarrow \mathcal{Q}^{-1}(x_q \oplus \delta_\texttt{info})$
            \State $g \leftarrow \nabla_zL(f_\texttt{score}(z),y)$
            \State $\tilde{g} \leftarrow \texttt{LiftToBits}(g,\mathcal{Q}, x_q\oplus\delta_\texttt{info})$
            \State $\delta' \leftarrow \delta_{\ell-1} \oplus \texttt{Threshold}_{\alpha_\ell}(\tilde{g})$
            \Comment{where $\tilde g_i \ge \alpha_\ell$}
            \State $\delta_\ell \leftarrow \texttt{HeuristicProjectToNull}(\delta')$
            \If{$||\mathcal{Q}^{-1}(x_q \oplus \texttt{info-extract}(\delta_\ell))-\mathcal{Q}^{-1}(x_q)||_\infty > \epsilon$}
                \State $\alpha_\ell \leftarrow \alpha_\ell/2$ and repeat lines 9-11. if $\alpha_\ell < \alpha_{\texttt{floor}}$, set $\delta_\ell \leftarrow \delta_{\ell-1}$
            \EndIf
        \EndFor
        \State \Return $\delta_{T_{\texttt{iter}}}$
    \end{algorithmic}
\end{algorithm}

Note that every pattern extends to one codeword $(\delta_\texttt{info},P\delta_\texttt{info})$, meaning that the syndrome constraint doesn't remove freedom over the bits the detector sees. In other words, re-encoding the information part of $\delta'$ is an exact projection that preserves every flip, and that is all $\mathcal{A}_2$ requires. Our constraint instead targets on air weight, $||\delta||_0=||\delta_\texttt{info}||_0+||P\delta_\texttt{info}||_0$, which $\mathcal{A}_1$ cares about, because the injected energy grows with each flipped bit. $\texttt{HeuristicProjectToNull}$ thus re-encodes by default, and gives the option to tradeoff some flips for a lower on air weight by moving toward the Hamming-optimal codeword. Ideally, we would take the Hamming-nearest codeword to $\delta'$, but this is NP-hard for general linear codes~\cite{berlekamp1978inherent}, which is why we looked for heuristics. First, we attempted to solve the $\mathbb{F}_2$ normal form system $B_{\mathcal{N}}^\top B_{\mathcal{N}}\beta=B_{\mathcal{N}}^\top \delta'$, but realized this doesn't have a least-squares interpretation on $\mathbb{F}_2$ as the dot product is isotropic over $\mathbb{F}_2$ (notice $x^\top x=\sum_ix_i^2=||x||_0 \pmod 2$ vanishes on every even-weight $x$), so $B_{\mathcal{N}}^\top B_{\mathcal{N}}$ can be singular regardless of $B_{\mathcal{N}}$'s rank. We thus looked to project $\delta'$ onto a chosen systematic set and re-encode, backed by a precomputed low weight codeword library. Section~\ref{sec:impl} describes the instantiation we evaluate, which replaces lines 7-9 with a continuous step on the dequantized telemetry and a snap to the lattice.

$\texttt{LiftToBits}$ is the transpose of the receiver-side dequantization map $\tilde{g}_i=(-1)^{(x_q\oplus\delta_\texttt{info})_i} \cdot 2^j\Delta_\texttt{LSB} \cdot g_{c(i)}$, where bit $i$ corresponds to the bit-plane $j$ coordinate $c(i)$. The threshold will keep $i$ if $\tilde{g}_i \ge \alpha$, meaning loss is increasing and the magnitude is greater than $\alpha$, which is the $\mathbb{F}_2$ equivalent of FGSM's sign step, but as the semantics don't transfer, $\alpha$ must be tuned empirically. 

\subsubsection{Linear-Integrity Impossibility}

The natural solution is to use a keyed linear MAC $H'$. We however prove that this is insufficient, as any linear check is recoverable, and a secret check stacked with the public code can still be bypassed.

\begin{theorem}[Linear-Integrity Impossibility Theorem]
\label{thm:notsafe}
Say $H' \in \mathbb{F}_2^{m' \times n}$ is a static linear check unknown to $\mathcal{A}$, who can observe input syndrome pairs $(x_i, s_i = H'x_i)$. Then:
\begin{enumerate}[label=(\alph*)]
    \item (For a non-adaptive $\mathcal{A}$ that observes $q \ge n$ with $n$ independent queries) If some $n$ of the $x_i$ are linearly independent, $H'$ is recovered with $O(n^3)$ operations over $\mathbb{F}_2$.
    \item (For an $\mathcal{A}$ that can choose $q=n$ chosen inputs) Then choosing $x_i=e_i$ gives $s_i=\texttt{col}_i(H')$ so $H'$ is recovered in $O(nm')$ time without the need for inversion.
    \item (If $\mathcal{A}$ can not choose the inputs) Then if the $x_i$ are independent and identically distributed uniformly, there is a probability $\prod_{j=1}^{n}(1-2^{-j})\approx(1/2;1/2)_\infty \approx 0.2888$ that $n$ of them are linearly independent. Taking $q \ge n + a$ pushes the probability above $1-2^{-a}$, so an $a=20$ gives the odds of failure at less than $10^{-6}$.
    \item (For an adaptive $\mathcal{A}$) Observing $s_i$ before choosing $x_{i+1}$ has no benefit, as $n$ linearly independent queries are necessary and sufficient.
\end{enumerate}
\end{theorem}

\begin{proof}
\leavevmode
\begin{enumerate}[label=(\alph*)]
    \item Let $X=[x_1 | x_2 | \ldots|x_n]$ and $S=[s_1 | s_2 | \ldots|s_n]=H'X$ where $X$ is invertible. Then $H'=SX^{-1}$ can be computed with Gaussian elimination in $O(n^3)$.
    \item Let $x_i=e_i$ and $X=I_n$. Then $S=H'$.
    \item We proceed via induction on the number of independent vectors. The base case is trivial. Assuming $x_1, \ldots , x_{i-1}$ spans a $(i-1)$ dimensional subspace, $x_i$ escapes with probability $1-2^{i-1-n}$, so the probability that all are independent is $\prod_{i=1}^n(1-2^{i-1-n})=\prod_{j=1}^n(1-2^{-j})$. For $q=n+a$ queries, they fail to span the subspace if they all lie in a linear hyperplane, of which there are $2^n-1$ possibilities, each containing a uniform point with probability $1/2$, so by a union bound, the probability of failing is $\leq (2^n-1)2^{-(n+a)}<2^{-a}$.
    \item Recovering the $m'n$ entries of $H'$ requires $n$ linearly independent inputs. A query in the span of previous queries gives no new information. Thus, adaptivity cannot make a dependent query independent, so it provides no gain. \qed
\end{enumerate}
\end{proof}

Thus, all static linear integrity defenses with observable syndromes (for example, secret parity checks and linear MACs) can be recovered by an adversary with polynomially many observed or chosen inputs. If a defender stacks the codes, the adversary does not even need syndromes, as the frames span $\mathcal{N}([H;H'])=\mathcal{N}(H) \cap \mathcal{N}(H')$, and so long as there are $\texttt{dim}(\mathcal{N}([H;H']))$ independent frames, because the kernel is still large, the NullSpace attack can run against the combined kernel. We test this empirically in Section~\ref{sec:failemplinint}, showing that after recovering a $16,200 \times 64,800$ secret $H'$ via Theorem~\ref{thm:notsafe}, the NullSpace attack, projected into the combined kernel, achieves the same success against the stacked $[H;H']$. The only difference was in the magnitude of forced collateral, not parity, which motivates non-linear (at least from the perspective of the adversary) defenses. This theorem does not apply to Carter-Wegman MACs~\cite{wegman1981new}, which have a linear hash with a pseudorandom pad that changes every message, a similar approach to our AMRCC.

\subsection{AMRCC Primitive}
\label{sec:amrcc}

\subsubsection{Construction of AMRCC}

We now present our defense, a per-frame keyed permutation cipher on bit positions applied to a message before LDPC encoding. As mentioned, we let $\texttt{PRG}: \{0,1\}^\lambda \times \mathbb{N} \to \mathcal{S}_k$ be the ChaCha20 Fisher-Yates permutation. The transmitter, for a frame $t$ gathers the 40 channel windows of telemetry, quantizes each to $\mathbb{F}_2^{800}$, and concatenates the 400 bit header to create $m_{\texttt{in},t} \in \mathbb{F}_2^{32,400}$. They then compute $\pi_t=\texttt{PRG}(K,t)$, encode $m_t=\pi_t\cdot m_{\texttt{in},t}$ so $c_t=\texttt{LDPC-enc}(m_t)$, which can be modulated and transmitted. The receiver demodulates to $\hat{c}_t$, LDPC-decodes to $\hat{m}_t$, independently computes $\pi_t=\texttt{PRG}(K,t)$, and recovers $\hat{m}_{\texttt{in},t}=\pi_t^{-1} \cdot \hat{m}_t$. Finally, they can then parse the header, split the channel slices, dequantize, and feed each window into the corresponding detector with the ground-side commands. 

The permutation is positioned between quantization and encoding, meaning that the LDPC encoder acts on the permuted bits in the same way it would regular message bits, requiring no codec modification. Using a keyed interleaver after encoding would also scatter perturbations, and would still let the decoder correct small ones, but it would require changes to standardized physical-layer protocols which are often deployed in fixed modem hardware at both ends of the link, making deployment infeasible in many cases. The permutation also does not affect the noise tolerance, and the decoder corrects channel noise in the same way. Furthermore, computationally, all that is needed is one Fisher-Yates pass and a PRG, which totals $O(k)$ per frame. Stream-cipher encryption techniques such as Advanced Encryption Standard in Counter Mode (AES-CTR) would be insufficient, as CTR mode is bit-malleable, so a flip at message position $i$ flips plaintext position $i$, and the NullSpace attack passes through unchanged. Authenticated encryption, on the other hand, does address this problem, which we will discuss in Section~\ref{sec:compothercrypto}. The novelty in AMRCC is not the primitive, as transposition ciphers are well established, but the placement and certified robustness it enables. We now describe it and its security more formally.

\begin{definition}[The AMRCC Primitive] An Adversarial-ML-Resistant Channel Coding for a detector $f:\mathbb{R}^d \to \mathcal{Y}$, public matrix $H \in \mathbb{F}_2^{(n-k) \times n}$, and weight bound $r \in \mathbb{N}$ has Probabilistic Polynomial Time (PPT) Algorithms $\texttt{KeyGen}(1^\lambda) \to K$, $\texttt{Enc}_K^t:\mathbb{F}_2^k \to \mathbb{F}_2^n$, and $\texttt{Dec}_K^t:\mathbb{F}_2^n \to \mathbb{F}_2^k$, where $\forall K,t,x$, we have $\texttt{Dec}_K^t(\texttt{Enc}_K^t(x))=x$.
\end{definition}

\begin{definition}[The Security Game $\texttt{Game}^{\mathcal{A},r,f}_{\texttt{AMRCC}}$]
\begin{enumerate}
    \item $K \leftarrow \texttt{KeyGen}(1^\lambda)$
    \item $\mathcal{A}$ observes $H$, $f$, and public parameters, but not $K$
    \item $\mathcal{A}$ queries $\texttt{EncOracle}(t,x) \to \texttt{Enc}_K^t(x)$ at most $\texttt{poly}(\lambda)$ times
    \item $\mathcal{A}$ outputs $(t^*, x^*, y^*, \delta^*)$ where $t^*$ was never queried, $||\texttt{info-extract}(\delta^*)||_0 \leq r$, and $y^* \ne f(\mathcal{Q}^{-1}(x^*))$
    \item We compute $c^*=\texttt{Enc}_K^{t^*}(x^*)$ and $\hat{c} = c^* + \delta^*$
    \item $\mathcal{A}$ wins if $H\hat{c}=0$ and $f(\mathcal{Q}^{-1}(\texttt{Dec}_K^{t^*}(\hat{c})))=y^*$
\end{enumerate}
Thus, $\texttt{Adv}^{\texttt{AMRCC}}_\mathcal{A}(r,f) = \mathbb{P}[\texttt{Game}=1]$
\end{definition}

\noindent We budget information weight rather than on air weight $||\delta^*||_0$, as for DVB-S2's dense $P$, the information patterns produced by our attacks have $\approx(n-k)/2$ parity flips, so an on air budget which is far below that would produce the low weight codewords of $\mathcal{C}$ and make the game trivial. This budget is the more permissive, creates a stronger adversary, and is the weight the receiver experiences.

Restricting the analysis to perturbations satisfying $H\hat c=0$ does not lose generality for codeword-symmetric decoders (such as syndrome-based or belief-propagation decoders). These decoders map any perturbation outside $\mathcal{C}$ to an equivalent codeword perturbation $\delta''$ determined solely by $\delta^*$. Thus, our bounds below remain applicable by letting $r$ account for $||\texttt{info-extract}(\delta'')||_0$, the effective perturbation weight seen by the receiver. Decoding failures are treated as denial-of-service attacks which are outside our defined scope.

We restrict $t^*$ rather than only $(t^*, x^*)$, as excluding only the pair $(t^*, x^*)$ would allow $\mathcal{A}$ to query $\texttt{EncOracle}(t^*,e_i)$ for all basis vectors, invert the public LDPC encoding, recover $\pi_{t^*}\cdot e_i$, and reconstruct $\pi_{t^*}$. This is consistent with nonce based encryption games where $t$ is the nonce. We do not claim confidentiality. We also give $\mathcal{A}$ chosen-input oracle access in the game. In practice, however, the adversary cannot choose inputs and only observes the actual transmitted frames, and $t$ increases monotonically, so the challenge counter $t^*$ is automatically unqueried. Any bound against the chosen-input adversary holds against this strictly weaker passive adversary. Finally, by this definition, $\mathcal{A}$ does not see the challenge codeword $c^*$ (we consider that class of adversaries in Theorem~\ref{thm:obs}).

\subsubsection{Formal Security of AMRCC}

\begin{lemma}[Uniform Hamming Sphere Under Random Permutations]
\label{lem:sphere}
    For any $\delta \in \mathbb{F}_2^k$ of weight $w$ and $\pi \sim \texttt{Unif}(\mathcal{S}_k)$, $\pi^{-1} \cdot \delta$ is uniformly distributed over $\mathcal{B}_w$.
\end{lemma}

\begin{proof}
    Firstly, $\texttt{supp}(\pi^{-1} \cdot \delta)=\pi(\texttt{supp}(\delta))$. Then, for a fixed $T=\texttt{supp}(\delta)$ of size $w$ and any size $w$ set $T'$, the number of $\pi$ with $\pi(T)=T'$ is $w!(k-w)!$, meaning that $\mathbb{P}[\pi(T)=T']$ is $w!(k-w)!/k!=1/ {\binom{k}{w}}$, uniform over the $\binom{k}{w}$ size $w$ subsets. Hence $\pi^{-1} \cdot \delta$ is uniform on $\mathcal{B}_w$. \qed 
\end{proof}

\begin{theorem}[The Security of AMRCC]
\label{thm:amrccsec}
    Given the AMRCC construction with a PRG-derived permutation family of distinguishing advantage $\epsilon_{\texttt{PRG}}(\lambda)$, for any PPT adversary $\mathcal{A}$ and weight bound $r$, we have
    \[
    \texttt{Adv}^{\texttt{AMRCC}}_\mathcal{A}(r,f) \leq \max_{w \le r}\eta_w(f) + \epsilon_{\texttt{PRG}}(\lambda) + (q+1)\epsilon_{\texttt{FY}} + \epsilon_{\texttt{dec}}
    \]
    \noindent where $\eta_w(f)$ is the natural Hamming robustness, $q$ is the number of oracle queries, $\epsilon_{\texttt{FY}}=O(k^2/2^L)$ is the Fisher-Yates near-uniformity defect (less than $2^{-34}$ for $L=64$), and $\epsilon_{\texttt{dec}}$ is the probability the decoder, given $\hat c\in\mathcal{C}$, does not return $\hat c$. Most decoders have syndrome-check early termination, and return a valid codeword unchanged, meaning $\epsilon_\texttt{dec}=0$.
\end{theorem}

\begin{proof}
We use a three step hybrid argument. Specifically, we go from the real PRG-driven game to an idealized game with true uniform permutations, then bound the winning probability. $\mathsf{Hyb}_0$ is the real game, $\pi_t=\texttt{PRG}(K,t)=\texttt{FY}(\texttt{ChaCha20}(K,t))$. $\mathsf{Hyb}_1$ replaces the ChaCha20 with independent uniform bit strings fed into Fisher Yates, $\pi_t=\texttt{FY}(U_t)$. Finally, $\mathsf{Hyb}_2$ independently and exactly takes $\pi_t \sim \texttt{Unif}(\mathcal{S}_k)$.

\noindent\textbf{Step 1 ($\mathsf{Hyb}_0\to \mathsf{Hyb}_1$ costs $\epsilon_{\texttt{PRG}}$).} We first let $\mathsf{Dist}$ be the distinguisher that gets bit strings $\{b_t\}$ from ChaCha20 outputs or uniform outputs. $\mathsf{Dist}$ computes $\pi_t=\texttt{FY}(b_t)$, then simulates $\mathcal{A}$'s interaction with $\texttt{EncOracle}$. Next, $\mathsf{Dist}$ lets $\hat{c}=\texttt{LDPC-enc}(\pi_{t^*}\cdot x^*)+\delta^*$, decodes with its own $\pi_{t^*}$, and outputs $[H\hat{c}=0]\wedge[f(\mathcal{Q}^{-1}(\texttt{Dec}^{t^*}(\hat{c})))=y^*]$. Every step occurs in polynomial time, so $\mathsf{Dist}$ is PPT. By the post-processing lemma for computational indistinguishability, $|\mathbb{P}[\texttt{win}\mid \mathsf{Hyb}_0]-\mathbb{P}[\texttt{win}\mid \mathsf{Hyb}_1]|\le\epsilon_{\texttt{PRG}}(\lambda)$.

\noindent\textbf{Step 2 ($\mathsf{Hyb}_1\to \mathsf{Hyb}_2$, costs $(q+1)\epsilon_{\texttt{FY}}$).} Fisher-Yates on uniform $L$ bit integers has total variation distance $\epsilon_{\texttt{FY}}=O(k^2/2^L)$ from $\texttt{Unif}(\mathcal{S}_k)$, which is experienced for each permutation. The win bit depends on which $q+1$ permutations are used (the $q$ queried plus $\pi_{t^*}$). By a union bound over total variation, $|\mathbb{P}[\texttt{win}\mid \mathsf{Hyb}_1]-\mathbb{P}[\texttt{win}\mid \mathsf{Hyb}_2]|\le(q+1)\epsilon_{\texttt{FY}}$.

\noindent\textbf{Step 3 (Bounding $\mathbb{P}[\texttt{win}\mid \mathsf{Hyb}_2]$).} Because $H\hat{c}=0$, we have $\delta^*\in\mathcal{N}(H)$, so $\delta^*=(\delta_{\texttt{info}},P\delta_{\texttt{info}})=\texttt{LDPC-enc}(\delta_{\texttt{info}})$ where $w_{\texttt{info}}=||\delta_{\texttt{info}}||_0\le r$. By the encoder's linearity, we see:

\[
    \hat{c}=\texttt{LDPC-enc}(\pi_{t^*}\cdot x^*)+\texttt{LDPC-enc}(\delta_{\texttt{info}}) =\texttt{LDPC-enc}(\pi_{t^*}\cdot x^*\oplus\delta_{\texttt{info}})\in\mathcal{C}.
\]

\noindent Except with probability at most $\epsilon_{\texttt{dec}}$, we see that $\texttt{info-extract}(\hat{c})=\pi_{t^*}\cdot x^*\oplus\delta_{\texttt{info}}$, meaning $\texttt{Dec}_K^{t^*}(\hat{c})=\pi_{t^*}^{-1}\cdot(\pi_{t^*}\cdot x^*\oplus\delta_{\texttt{info}}) =x^*\oplus V$ and $V=\pi_{t^*}^{-1}\cdot\delta_{\texttt{info}}$ by distributing over $\oplus$ and $\pi^{-1}\cdot(\pi\cdot x)=x$. Since $t^*$ was not queried and all the $\pi_t$ are independent in $\mathsf{Hyb}_2$, all $\mathcal{A}$ sees is a function of $\{\pi_t:t\ne t^*\}$ which is independent of $\pi_{t^*}$. This is true for an adaptive $\mathcal{A}$ who can query $t>t^*$, since the restriction is on $t^*$, not on how it is ordered. Thus $\delta_{\texttt{info}}$ is independent of $\pi_{t^*}$, and conditioning on $\delta_{\texttt{info}}$ would still leave $\pi_{t^*}$ uniform, as by our lemma, $V$ is uniform over $\mathcal{B}_{w_{\texttt{info}}}$. As $\mathcal{A}$ is already committed to $y^*\ne f(\mathcal{Q}^{-1}(x^*))$, we see:
\[
\{V:f(\mathcal{Q}^{-1}(x^*\oplus V))=y^*\}\subseteq\{V:f(\mathcal{Q}^{-1}(x^*\oplus V))\ne f(\mathcal{Q}^{-1}(x^*))\},
\]

\noindent Which means that $\mathbb{P}_V[\mathcal{A}\texttt{ wins}]=\mathbb{P}_V[f(\mathcal{Q}^{-1}(x^*\oplus V))=y^*] \le\eta_{w_{\texttt{info}}}(f,x^*)\le\eta_{w_{\texttt{info}}}(f)$. We can then add $\le\epsilon_{\texttt{dec}}$ and maximize over $w_{\texttt{info}}\le r$ to get $\mathbb{P}[\texttt{win}\mid \mathsf{Hyb}_2]\le\max_{w\le r}\eta_w(f)+\epsilon_{\texttt{dec}}$.

\noindent Summing the three hybrid costs gives us our bound. \qed
\end{proof}

As a corollary, we immediately see that for a binary $\mathcal{Y}$ (anomaly or normal), the targeted and untargeted win conditions are the same, so the bound is tight, $\texttt{Adv}^{\texttt{AMRCC}}_\mathcal{A}(r,f)=\max_{w\le r}\eta_w(f)\pm(\epsilon_{\texttt{PRG}}+(q+1)\epsilon_{\texttt{FY}}+\epsilon_{\texttt{dec}})$. For a multi-class $\mathcal{Y}$, the bound is loose by at most a factor of $|\mathcal{Y}|-1$. Because $\mathcal{A}$ gets to choose $x^*$, $\eta_w(f)$ is a supremum that frames already near the detection threshold can push close to 1, for example by turning a normal frame into a false alarm. However, this does not mean that typical targeted frames are equally vulnerable. For frames drawn from the distribution an adversary actually targets, Theorem~\ref{thm:obs} gives the averaged bound that our empirical estimates measure.

The detector's 250 step lookback spans several frames, and anomalies can span many more (33 for D-1, as we will see in Section~\ref{sec:amrcceffectivness}). Per-frame permutations are independent, so an adversary that perturbs frames $t_1,\ldots,t_F$ with information weights $w_1,\ldots,w_F$ creates receiver side perturbations that are independent and uniform on $\mathcal{B}_{w_1}\times\cdots\times\mathcal{B}_{w_F}$ by Lemma~\ref{lem:sphere}. Theorem~\ref{thm:amrccsec} thus extends with $F$ unqueried challenge counters, replacing $(q+1)\epsilon_\texttt{FY}$ by $(q+F)\epsilon_\texttt{FY}$, $\epsilon_\texttt{dec}$ by $F\epsilon_\texttt{dec}$, and $\eta_w$ by the probability that independent uniform flips of these weights change the decision. Our D-1 measurement represents this multi-frame quantity.

Because a permutation matrix is linear over $\mathbb{F}_2$, it is natural to consider whether Theorem~\ref{thm:notsafe} recovers $\pi_t$. It does not. Theorem~\ref{thm:notsafe} requires input-output pairs of one fixed map, but for AMRCC, each frame uses a new $\pi_t=\texttt{PRG}(K,t)$. Although the systematic part of $c_t$ reveals $\pi_t\cdot m_{\texttt{in},t}$, it is a single pair for a single-use map. Recovering $\pi_{t+1}$ from past frames means distinguishing the PRF, per Theorem~\ref{thm:permrechad}.

\begin{theorem}[Computation-Assumption-Free Precursor]
    In the truly uniform permutation world where $\pi_t\sim \texttt{Unif}({\mathcal{S}_k})$ with no PRG and an exact decoder, for any computationally unbounded $\mathcal{A}$, we have $\texttt{Adv}^{\texttt{AMRCC}}_\mathcal{A}(r,f)\le\max_{w\le r}\eta_w(f)$, and there is no $\epsilon_{\texttt{PRG}}$ or computational assumption.
\end{theorem}

\begin{proof}
    As in $\mathsf{Hyb}_2$ in Theorem~\ref{thm:amrccsec}, $\epsilon_{\texttt{PRG}}=\epsilon_{\texttt{FY}}=0$, and with an exact decoder, $\epsilon_{\texttt{dec}}=0$. Unboundedness doesn't matter because the argument only cares that $\mathcal{A}$ has a view independent of $\pi_{t^*}$. This means $I(V;\texttt{view}\setminus\delta_{\texttt{info}}|\delta_{\texttt{info}})=0$, or that when conditioned on $\delta_{\texttt{info}}$, the support image $\pi(\texttt{supp}(\delta_{\texttt{info}}))$ is uniform over the size $w$ subsets independent of $\mathcal{A}$'s view. This is distinct from Wyner-style information-theoretic security, as $\eta_w$ is specific to $f$ rather than a noise quantity. \qed
\end{proof}

\begin{theorem}[Permutation Recovery Hardness]
\label{thm:permrechad}
Any PPT adaptive chosen-input $\mathcal{A}$ with oracle access to $\texttt{EncOracle}$ on chosen $(t,x_t)$ pairs for $t \leq \nu$ can distinguish its view together with $\pi_{\nu+1}$ from the same computed with independent uniform permutations, with advantage at most $\epsilon_{\texttt{PRG}}(\lambda) + (\nu+1)\epsilon_{\texttt{FY}}$. A weaker passively observant adversary shares this bound.
\end{theorem}

\begin{proof}
    If we have a distinguisher $\mathcal{A}_{\texttt{perm}}$ with advantage $\epsilon$, we can build a PRG distinguisher $\mathcal{A}_{\texttt{PRG}}$ by taking each query $(t, x_t)$, setting $\pi_t=\texttt{FY}(b_t)$ from its challenger's strings, answering with $c_t=\texttt{LDPC-enc}(\pi_t\cdot x_t)$, and forwarding $\mathcal{A}_{\texttt{perm}}$'s guess. By the post-processing lemma, applying Fisher-Yates to already indistinguishable bit streams preserves indistinguishability with error $(\nu+1)\epsilon_\texttt{FY}$. Fisher-Yates on uniform bits also gives uniform permutations, so $\mathcal{A}_{\texttt{PRG}}$ inherits $\mathcal{A}_{\texttt{perm}}$'s advantage, which only satisfies PRG security if $\epsilon \leq \epsilon_\texttt{PRG} + (\nu+1)\epsilon_{\texttt{FY}}$. \qed
\end{proof}

It is important to note that recovery fails because of two mechanisms. Cross-frame recovery is PRG hard by Theorem~\ref{thm:permrechad}. Within-frame recovery, however, is a different story. An observer of $c_t$ can learn which positions of $\pi_t\cdot x_t$ are ones, but nothing else about $\pi_t$, even if it knows $x_t$ by Lemma~\ref{lem:strat}. We now introduce Theorem~\ref{thm:obs} which bounds this case against \textbf{frame-observing} adversaries.

Our previous game let $\mathcal{A}$ choose $x^*$ but not see $c^*$, which models a \textbf{frame-blind} adversary. $\mathcal{A}$ that observes bits to flip them must see $c^*$ first, and because the code is systematic, $c^*$ contains $O=\pi_{t^*}\cdot x^*$ in the clear. We now modify our game in two ways. First, the challenger takes $x^*$ from the distribution $\mathcal{X}$ of frames the adversary targets and reveals it to $\mathcal{A}$. This matches reality, as the adversary does not create the telemetry, and it is necessary. For a chosen, observed $x^*$ of weight one, $O$ reveals $\pi_{t^*}$ on its support, so no permutation based scheme withstands chosen and observed inputs. Second, $\mathcal{A}$ receives $c^*$ before outputting $(y^*,\delta^*)$. With $T=\texttt{supp}(x)$, we define the stratified sphere $\mathcal{B}_{w_1,w_0}(x)=\{v:|\texttt{supp}(v)\cap T|=w_1,\ |\texttt{supp}(v)\setminus T|=w_0\}$ and the stratified robustness $\eta_{w_1,w_0}(f,x)=\mathbb{P}_{V\sim\texttt{Unif}(\mathcal{B}_{w_1,w_0}(x))}[f(\mathcal{Q}^{-1}(x\oplus V))\ne f(\mathcal{Q}^{-1}(x))]$.

\begin{lemma}[Stratified Hamming Sphere]\label{lem:strat}
Fix $x\in\mathbb{F}_2^k$, let $\pi\sim\texttt{Unif}(\mathcal{S}_k)$ and $O=\pi\cdot x$, and let $\delta$ be any function of $O$ and of randomness independent of $\pi$. Let $w_1=|\texttt{supp}(\delta)\cap\texttt{supp}(O)|$ and $w_0=|\texttt{supp}(\delta)\setminus\texttt{supp}(O)|$. Conditioned on $(O,\delta)$, $V=\pi^{-1}\cdot\delta$ is uniform on $\mathcal{B}_{w_1,w_0}(x)$.
\end{lemma}

\begin{proof}
Let $T=\texttt{supp}(x)$ and $S=\texttt{supp}(\delta)$. Since $O_i=x_{\pi(i)}$, $\texttt{supp}(O)=\pi^{-1}(T)$, so conditioning on $O$ conditions on $\pi$ mapping $\texttt{supp}(O)$ onto $T$. The $|T|!\,(k-|T|)!$ such permutations remain equally likely, and $\delta$ is independent of which one occurred. Under them, $\pi(S\cap\texttt{supp}(O))$ is a uniform $w_1$-subset of $T$ and $\pi(S\setminus\texttt{supp}(O))$ an independent uniform $w_0$-subset of $T^c$. Since $\texttt{supp}(V)=\pi(S)$, $V$ is uniform on $\mathcal{B}_{w_1,w_0}(x)$. \qed
\end{proof}

\noindent Lemma~\ref{lem:sphere} is the special case in which $\delta$ ignores $O$. $w_1$ is then hypergeometric, and the resulting mixture of strata is uniform on $\mathcal{B}_w$.

\begin{theorem}[Security Against Frame-Observing Adversaries]\label{thm:obs}
In our previous game modified so that $x^*\leftarrow\mathcal{X}$ is drawn by the challenger and revealed to $\mathcal{A}$, and $\mathcal{A}$ receives $c^*$ before outputting $(y^*,\delta^*)$,
\[
\texttt{Adv}^{\texttt{AMRCC}}_\mathcal{A}(r,f)\le\mathbb{E}_{x\sim\mathcal{X}}[\max_{w_1+w_0\le r}\eta_{w_1,w_0}(f,x)]+\epsilon_\texttt{PRG}(\lambda)+(q+1)\epsilon_\texttt{FY}+\epsilon_\texttt{dec}.
\]
If $\mathcal{A}$ does not receive $c^*$, the same bound holds with $\eta_{w_1,w_0}$ replaced by $\eta_{w_1+w_0}$.
\end{theorem}

\begin{proof}
Steps 1 and 2 of Theorem~\ref{thm:amrccsec} apply unchanged. The distinguisher receives $x^*\leftarrow\mathcal{X}$ as auxiliary input, which is valid since $x^*$ is independent of $K$, and, in the observing case, gives $\mathcal{A}$ the challenge codeword computed from its own $\pi_{t^*}$. In Step 3, $\mathcal{A}$'s view consists of $x^*$, $O=\pi_{t^*}\cdot x^*$ (which determines $c^*$), the oracle answers, and its coins, all of which except $O$ are independent of $\pi_{t^*}$ in $\mathsf{Hyb}_2$. By Lemma~\ref{lem:strat}, conditioned on $x^*$ and the view, $V=\pi_{t^*}^{-1}\cdot\delta_\texttt{info}$ is uniform on $\mathcal{B}_{w_1,w_0}(x^*)$, where $(w_1,w_0)$ is fixed by $\delta_\texttt{info}$ and $O$. Hence $\mathcal{A}$ wins with probability at most $\eta_{w_1,w_0}(f,x^*)+\epsilon_\texttt{dec}$. Maximizing over the adversary's choice of stratum and averaging over $x^*$ gives the bound. Without $c^*$, Lemma~\ref{lem:sphere} replaces Lemma~\ref{lem:strat}. \qed
\end{proof}

Observing the frame thus only gives the adversary the choice of stratum to target. It can aim every flip at a one of $x^*$ (or every flip at a zero), making the dequantized perturbation sign-coherent. However, the adversary cannot control which positions within the chosen stratum are flipped, as the flipped positions remain uniform over all ones (or zeros) of the frame, across all 40 channels and every bit plane. Within a frame this is all an observer learns about $\pi_{t^*}$, even with exact knowledge of $x^*$. Corollary~\ref{cor:stratenergy} will show that the scattering mechanism behind small $\eta_w$ survives stratification at small $w$. In the \textbf{frame-blind} case, the theorem tightens the bound of Theorem~\ref{thm:amrccsec} for a challenger-drawn $x^*$, since $\mathbb{E}_x[\max_w\eta_w(f,x)]\le\max_w\eta_w(f)$. Because it averages over $x\sim\mathcal{X}$, it is the form our held-out estimates employ.

\begin{theorem}[LDPC Error Correction Still Works]
\label{thm:ldpcworks}
Let $\mathcal{C}$ be the codespace of $H$ and $\pi \in \mathcal{S}_k$. Then $\mathcal{C}_\pi=\{\texttt{LDPC-enc}(\pi\cdot m):m \in \mathbb{F}_2^k\}=\mathcal{C}$.
\end{theorem}

\begin{proof}
    $\texttt{LDPC-enc}$ is a bijective linear map $\mathbb{F}_2^k \to \mathcal{C}$ and $\pi$ is a bijection on $\mathbb{F}_2^k$, meaning their composition is a bijection $\mathbb{F}_2^k \to \mathcal{C}$. Substituting $m'=\pi\cdot m$, $\mathcal{C}_\pi=\{\texttt{LDPC-enc}(m'):m' \in \mathbb{F}_2^k\}=\mathcal{C}$. \qed
\end{proof}

As a corollary, the keyed permutation does not change the codespace, minimum distance, or decoding complexity, nor the frame error rate or average bit error rate under any position-symmetric channel (like Additive White Gaussian Noise (AWGN), Binary Symmetric Channel (BSC), or Binary Erasure Channel (BEC)). DVB-S2 and CCSDS LDPC codes are irregular, so residual errors after a decoding failure are not uniform over information positions. Our permutation spreads them uniformly over telemetry bit planes. Deployments that rely on unequal error protection (such as those mapping MSBs to high-degree variable nodes), or channels that are position dependent, can restrict $\pi$ to permute within equal-protection groups, but the adversary then chooses how many flips land in each group, so our bounds hold with $\mathcal{B}_w$ replaced by a product of per-group spheres maximized over that allocation, which is weaker when groups align with bit planes. Our defense is strictly additive and only costs a single PRG evaluation and shuffle per frame, with no degradation of the frame error rate.

\subsubsection{Positioning with Other Cryptographic Schemes}
\label{sec:compothercrypto}

AMRCC and the existing McEliece cryptosystem both hide part of a linear code's encoding (AMRCC hides only the message-side map, like a per-frame $S$, and keeps the code public), but do so for different reasons. McEliece publishes $G'=P_\texttt{McE}G_\texttt{Goppa}S$, keeping $P_\texttt{McE}$, $G_\texttt{Goppa}$, and $S$ secret. Security reduces to syndrome decoding a random code and the assumption that the disguised Goppa code is indistinguishable from a random one. The difference is that McEliece gives confidentiality with a public key, whereas AMRCC protects the detector's decision with a per frame symmetric hidden key. AMRCC is also significantly more efficient. A McEliece-style AMRCC could also hide the code itself, at the cost of a non-standard decoder, but security would then fall to whether LDPC sub-families allow for structural hiding without distinguisher attacks, which is an open question. We do not need this assumption, as our security reduces to the detector's Hamming robustness and PRG indistinguishability.

When SDLS authenticated encryption or another MAC is an option, it should be used. A $\gamma$-bit tag bounds forgery by roughly $q_v2^{-\gamma}$ over $q_v$ verification attempts independently of $f$. Our AMRCC is targeting the links that motivate this paper where authentication is not deployed, and differs from a MAC in meaningful ways. Firstly, AMRCC needs no tag field. MACs use tag fields (for example, SDLS uses a header and trailer~\cite{sdls}), which changes the frame data field and the managed parameters of the nodes that parse it. AMRCC simply reorders bits inside an unchanged frame, only needing a counter $t$ for metadata. Secondly, MACs are fail-closed. Once they detect tampering, they discard the frame, and telemetry downlinks have no link-layer retransmission (CCSDS Communications Operation Procedure 1 (COP-1) Automatic Repeat reQuest (ARQ) only applies to commands), so an adversary that changes anomaly frames still keeps anomalies from the watchdog in real time, as ground operators will only see tampering, and not realize there is an anomaly. Forcing decoding failures could suppress AMRCC frames too, but that is a denial of service attack, outside our scope, and takes many more flips than the single flip that makes a MAC drop a frame. AMRCC, in contrast, is fail-operational. The frame is still delivered and the detector's decision survives except with probability $\eta$ (Theorems~\ref{thm:amrccsec} and~\ref{thm:obs}). In summary, AMRCC is focused on protecting the detector's decision, rather than the data being transmitted. Thus, AMRCCs and MACs compose rather than compete. Working together, a MAC computed over the permuted frame allows the receiver to flag (rather than drop) frames whose tag fails, while AMRCC still protects the detector's decision on them, so operators receive both the tamper alarm and the anomaly alarm. We do not claim AMRCC is cheaper than a MAC, as the shuffle costs $(k-1)L$ bits of keystream per frame (more than a MAC over the same frame). We provide timings in Section~\ref{sec:timingg} to compare keystream generators for AMRCC.

\subsection{Code-Smoothing Certified Robustness}
\label{sec:codesmooth}

Cohen et al.~\cite{cohen2019certified} showed that averaging a base classifier over Gaussian input noise produced a smoothed classifier with a pointwise $L_2$ radius. We employ a similar strategy to illustrate the effectiveness of AMRCC, but using an expected-case-over-keys guarantee instead of pointwise, and the Hamming weight norm rather than $L_2$. We do this because Cohen's smoothed classifier $g(x)=\arg\max_y\mathbb{P}_\xi[f(x+\xi)=y]$ is a single function on a Euclidean ball. In our setting, the receiver runs $f$ on one key determined reconstruction for each frame. There is no averaging over the keys. Our certificate is thus a probability over the key distribution, which although a weaker statement, still provides meaningful insight. 

\begin{definition}[Per-Frame Key-Randomized Classifier]
    Given a base classifier $f$ and per-frame permutation distribution $\mathcal{P}$ over $\mathcal{S}_k$, the per-frame randomized prediction at $x_q \in \mathbb{F}_2^k$ is the random variable $\tilde f(x_q;\pi)=f(\mathcal{Q}^{-1}(x_q \oplus \pi^{-1} \cdot \delta_\texttt{info}))$ where $\pi \sim \mathcal{P}$ and $\delta_\texttt{info}$ is the information-bit perturbation $\mathcal{A}$ contributes.
\end{definition}

\begin{theorem}[Expected Case Code-Smoothing Certificate]
\label{thm:codesmooth}
    Let $f$ be any classifier, $x_q \in \mathbb{F}_2^k$, $r \in \mathbb{N}$, and $\bar y=f(\mathcal{Q}^{-1}(x_q))$ the clean decision. For some $w^* \leq r$ and probability bound $p_A$, we let $\mathbb{P}_{V\sim\texttt{Unif}\,\mathcal{B}_{w^*}}[f(\mathcal{Q}^{-1}(x_q\oplus V))=\bar y]\ge p_A$. Then under our keyed permutation defense with a PRG advantage $\epsilon_{\texttt{PRG}}$, for any \textbf{frame-blind} adversary choosing $\delta_\texttt{info}$ of weight $w^*$, we have $\mathbb{P}_\pi[\tilde f(x_q;\pi)\ne \bar y]\le1-p_A+\epsilon_{\texttt{PRG}}+\epsilon_\texttt{FY}$. In particular, if $p_A > 1/2$, the per-frame prediction has a probability $> 1/2 - \epsilon_\texttt{PRG}-\epsilon_\texttt{FY}$ of being correct over the key distribution.
\end{theorem}

\begin{proof}
    By Lemma~\ref{lem:sphere}, $V=\pi^{-1} \cdot \delta_\texttt{info}$ is uniform on $\mathcal{B}_{w^*}$ in an ideal world, so $\mathbb{P}_{V}[f(\mathcal{Q}^{-1}(x_q\oplus V))\ne \bar y]\le1-p_A$. In the PRG world by the post-processing lemma on the $[0,1]$ bounded statistic, $Y=\mathbf 1[f(\mathcal{Q}^{-1}(x_q\oplus V))\ne \bar y]$ costs $\epsilon_\texttt{PRG}+\epsilon_\texttt{FY}$ (Steps 1-2 of Theorem~\ref{thm:amrccsec}), which gives us the desired bound. Against a \textbf{frame-observing} adversary, the same argument with Lemma~\ref{lem:strat} holds with $\mathcal{B}_{w^*}$ replaced by the adversary's stratum $\mathcal{B}_{w_1,w_0}(x_q)$. \qed
\end{proof}

As a corollary, if we define (with $\eta_0=0$):
\[
    r_\texttt{cert}(f,x_q)=\max\{w'\in \mathbb{N}\cup\{0\}:\eta_w(f,x_q)<\frac{1}{2}\ \forall \ 1\le w\le w'\}
\]
\noindent then for any \textbf{frame-blind} adversary choosing $\delta_\texttt{info}$ with $w \le r_\texttt{cert}(f,x_q)$, the keyed-randomized classifier is correct with probability greater than $1/2 - \epsilon_\texttt{PRG}-\epsilon_\texttt{FY}$ over the keys. 

We use a downward closed definition, that the certificate holds up to $r_\texttt{cert}$, because in a Hamming setting, unlike a Gaussian setting, there is no forced monotonicity of $\eta_w$ in $w$. When $\eta_w$ is monotone (which is common), this strict form is the same as a simpler $\max \{w:\eta_w < 1/2\}$. Over $F$ attacked frames, the expected number of errors in the keyed-randomized classifier is at most $F(1-p_A+\epsilon_\texttt{PRG}+\epsilon_\texttt{FY})$. For mission critical detection, we ideally want a $p_A$ close to 1. More generally, for a tolerated per-frame miss probability $\tau$, let $r^\tau_\texttt{cert}(f,x_q)=\max\{w'\in\mathbb{N}\cup\{0\}:\eta_w(f,x_q)<\tau\ \forall\,1\le w\le w'\}$ so that any \textbf{frame-blind} adversary with $w\le r^\tau_\texttt{cert}(f,x_q)$ succeeds on frame $x_q$ with probability below $\tau+\epsilon_\texttt{PRG}+\epsilon_\texttt{FY}$. The threshold $\tau=1/2$ above mirrors Cohen et al.~\cite{cohen2019certified}, where it guarantees a majority vote. Here, $f$ runs once per frame, so $\tau=1/2$ only marks where the guarantee stops being trivial, while mission-critical use necessitates a small $\tau$. Nothing in the link enforces a weight bound. $r$ is the parameter of the guarantee, as the radius is in Cohen et al.~\cite{cohen2019certified}, and at large $w$ the scattered flips corrupt MSBs across all 40 channels, which is gross corruption rather than stealthy evasion.

Before moving on, we find it important to explain why we expect $\eta_w$ to be small when the detector has a low-dimensional adversarial subspace. The following assumes $k=k_\texttt{LDPC}=32,400$ and $d=k/b=4,050$ for 8-bit quantization (4,000 telemetry coordinates and 50 header coordinates). 

\begin{definition}[Adversarial Subspace]
    For $f_\texttt{score}:\mathbb{R}^d \to \mathbb{R}^{d_{\text{out}}}$, using an element of the Clarke generalized Jacobian at non-differentiable points, the $d_\texttt{adv}$ effective adversarial subspace $V_f^{d_\texttt{adv}}(x) \subset \mathbb{R}^d$ is the span of the top $d_\texttt{adv}$ right singular vectors of $J_{f_\texttt{score}}(x) \in \mathbb{R}^{d_{\text{out}} \times d}$.
\end{definition}

\begin{lemma}[Quadratic Form of Uniform Hamming Vectors]
\label{lem:quadform}
If $v \sim \texttt{Unif}(\mathcal{B}_w)$ and $A \in \mathbb{R}^{k \times k}$ is symmetric PSD, then
\[
\mathbb{E}_v[v^\top A\,v]=\frac{w(k-w)}{k(k-1)}\texttt{tr}(A)+\frac{w(w-1)}{k(k-1)}\mathbf{1}^\top A\mathbf{1}
\]
\end{lemma}

\begin{proof}
    $\mathbb{E}[v_i]=\mathbb{E}[v_i^2]=w/k$ and $\mathbb{E}[v_iv_j]=w(w-1)/(k(k-1))$ for $i\ne j$. If we expand $v^\top A v=\sum_{i,j}A_{ij}v_iv_j$ and use $\sum_{i\ne j}A_{ij}=\mathbf{1}^\top A\mathbf{1}-\texttt{tr}(A)$, then we get:
    \[
\mathbb{E}[v^\top A v]=\frac wk\texttt{tr}(A)+\frac{w(w-1)}{k(k-1)}(\mathbf{1}^\top A\mathbf{1}-\texttt{tr}(A)) =\frac{w(k-w)}{k(k-1)}\texttt{tr}(A)+\frac{w(w-1)}{k(k-1)} \mathbf{1}^\top A\mathbf{1}.
\] \qed
\end{proof}

\begin{theorem}[Signed Receiver-Side Hybrid Dimension Theorem]
\label{thm:hybriddim}
Let $V_f^{d_\texttt{adv}}(x) \subset \mathbb{R}^d$ be the adversarial subspace, $D \in \mathbb{R}^{d \times k}$ be the unsigned bit to coordinate map where row $j$ is the bit weights $2^0\Delta_{\texttt{LSB}}, \ldots, 2^{b-1}\Delta_\texttt{LSB}$ at the $b$ bit positions of coordinate $j$, and $S(x_q)=\texttt{diag}((-1)^{x_{q,i}})$ is the receiver-side sign matrix. If we let $c_\texttt{quant}=\sum_{i \in \texttt{coord}_j}D^2_{j,i}$, meaning that $DD^\top = c_\texttt{quant}I_d$, then for a weight $w$ information-bit perturbation $\delta_\texttt{info}$ and $\pi \sim \texttt{Unif}(\mathcal{S}_k)$, we have:

\[
\mathbb{E}_\pi[||\Pi_{V_f}\,D\,S(x_q)\,\pi^{-1}\cdot\delta_\texttt{info}||_2^2] =\frac{w(k-w)}{k(k-1)}c_\texttt{quant}d_\texttt{adv} +\frac{w(w-1)}{k(k-1)}||\Pi_{V_f}Ds(x_q)||_2^2
\]

\noindent where $s(x_q)=((-1)^{x_{q,i}})_i$ is the sign vector. The first term is the random direction trace contribution, the second term is a correction that does nothing if $Ds(x_q) \perp V_f$.

\end{theorem}

\begin{proof}
    If we let $v=\pi^{-1} \cdot \delta_\texttt{info}$, which is uniform over $\mathcal{B}_w$ by Lemma~\ref{lem:sphere}, and $u=S(x_q)v$ so that $u_i=s_i(x_q)v_i$, and $A_\Pi=D^\top \Pi_{V_f}D$, which is symmetric PSD, then $||\Pi_{V_f}Du||^2=u^\top A_\Pi u$. Because $\mathbb{E}[u_i^2]=\mathbb{E}[v_i]=w/k$ and $\mathbb{E}[u_iu_j]=s_is_jw(w-1)/(k(k-1))$, we see that:
\[
\mathbb{E}[u^\top A_\Pi u]=\frac wk\texttt{tr}(A_\Pi)+\frac{w(w-1)}{k(k-1)}(s^\top A_\Pi s-\texttt{tr}(A_\Pi))
=\frac{w(k-w)}{k(k-1)}\texttt{tr}(A_\Pi)+\frac{w(w-1)}{k(k-1)}s^\top A_\Pi s.
\]
\noindent And because $DD^\top=c_\texttt{quant}I_d$ and the trace cyclicity property, $\texttt{tr}(A_\Pi)=\texttt{tr}(DD^\top\Pi_{V_f})=c_\texttt{quant}\texttt{tr}(\Pi_{V_f})=c_{\texttt{quant}}d_\texttt{adv}$, and $s^\top A_\Pi s=||\Pi_{V_f}Ds||^2$ \qed

\end{proof}

For a frame read by 40 detectors, replacing $\Pi_{V_f}$ by $M=\sum_{i=1}^{40}\Pi_\texttt{tel}\Pi_{V_{f_i}}\Pi_\texttt{tel}$ (each detector's projector restricted to the frame coordinates it reads) turns each squared norm into the sum of the detectors' projected energies. The proof only uses that $D^\top MD$ is PSD with trace $c_\texttt{quant}\texttt{tr}(M)$, so the identity holds with $d_\texttt{adv}=\texttt{tr}(M)=d_{\texttt{adv}|\texttt{frame}}$.

As a corollary, note that on average over a uniformly random $x_q$, $\mathbb{E}_{x_q}||\Pi_{V_f}Ds(x_q)||^2=c_\texttt{quant}d_\texttt{adv}$, and the cross term equals the trace term but multiplied by $w(w-1)/(k(k-1)) \ll 1$ and is dominated by the main term for $w \ll k$. Compared to the optimal aligned MSB attack where all $w$ flips are at MSBs of $V_f$ aligned coordinates, getting $\leq \Delta^2_{\texttt{MSB}}w$ when $w \leq d_\texttt{adv}$, the random permutation defense reduces projected energy by up to a factor of:
\[
\frac{k}{d_{\texttt{adv}}}\cdot\frac{\Delta_\texttt{MSB}^2}{c_\texttt{quant}}\approx 243 \quad (d_{\texttt{adv}|{\texttt{frame}}} \approx100), 486(\approx50), 972(\approx25)
\]

\noindent for an 8-bit quantization where $c_\texttt{quant}/\Delta_\texttt{MSB}^2=(4^b-1)/(3 \cdot 4^{b-1}) \to \frac43$.

That factor is an on-average claim. For a specific $x_q$, the cross term is bounded by $||Ds(x_q)||^2 \leq d \Delta_{\texttt{max}}^2 \approx 4d(\Delta_\texttt{max} = (2^b-1)\Delta_{\texttt{LSB}} \approx 2 \Delta_\texttt{MSB})$, which means the worst case ratio between the cross and the main is $\approx 3wd/(d_\texttt{adv}k)$. With parameters $w=100$, $d=4,050$, and $k=32,400$, this is $0.375$ at $d_{\texttt{adv}|\texttt{frame}}=100$, or $0.75$ at $50$, or $1.5$ at $25$. This means the multiplier is moving negatively while the headline factor moves positively. In other words, a tighter adversarial subspace gives a larger headline reduction, but a wider worst-case gap. Even so, the worst case $x_q$ reduction remains approximately $389\times$ at $d_\texttt{adv}=25$. This worst-case ratio grows linearly in $w$ and reaches 1 near $w\approx d_\texttt{adv}k/(3d)$ ($\approx107$ at $d_{\texttt{adv}|\texttt{frame}}=40$), beyond which the headline factor no longer describes adversarially aligned frames. On average over $x_q$, the cross term is $(w-1)/(k-w)$ times the main term, which stays below one half up to $w\approx k/3$ and so covers every weight in Section~\ref{sec:results}.

It is also important to note that Theorem~\ref{thm:hybriddim} computes projected energy, not success, as whether the reduced energy fails to cross $f$'s decision boundary depends on $f$'s Lipschitz constant and margin, which the theorem can not control. The load bearing security parameter is $\eta_w$ in Theorem~\ref{thm:amrccsec}. Theorem~\ref{thm:hybriddim} is a heuristic for why we expect $\eta_w$ to be small when measured empirically. Regardless, its trace term, and with it the $k/d_\texttt{adv}$ scaling, is exact.

\begin{corollary}[Stratified Projected Energy]\label{cor:stratenergy}
Let $v\sim\texttt{Unif}(\mathcal{B}_{w_1,w_0}(x_q))$, $T=\texttt{supp}(x_q)$, $W=|T|$, $w=w_1+w_0$, and $\rho=\min(W,k-W)/k$. Then
\[
\mathbb{E}\|\Pi_{V_f}DS(x_q)v\|_2^2\le\frac{w}{\rho k}\,c_\texttt{quant}d_\texttt{adv}+\|\Pi_{V_f}D\mu\|_2^2,\qquad \text{and} \qquad \mu=-\tfrac{w_1}{W}\mathbf{1}_T+\tfrac{w_0}{k-W}\mathbf{1}_{T^c}.
\]
\end{corollary}

\begin{proof}
With $u=S(x_q)v$ and $A_\Pi=D^\top\Pi_{V_f}D$, $\mathbb{E}[u^\top A_\Pi u]=\texttt{tr}(A_\Pi\,\texttt{Cov}(u))+\mu^\top A_\Pi\mu$ with $\mu=\mathbb{E}u$. The sign of $S(x_q)$ is constant on $T$ and on $T^c$, so $\texttt{Cov}(u)=\texttt{Cov}(v)$, which is block diagonal. Sampling without replacement gives blocks $\preceq\frac{w_1}{W}I_T$ and $\preceq\frac{w_0}{k-W}I_{T^c}$. Since $A_\Pi\succeq0$, we have $\texttt{tr}(A_\Pi\,\texttt{Cov}(u))\le\max(\frac{w_1}{W},\frac{w_0}{k-W})\,\texttt{tr}(A_\Pi)\le\frac{w}{\rho k}c_\texttt{quant}d_\texttt{adv}$. \qed
\end{proof}

\noindent Relative to Theorem~\ref{thm:hybriddim}, observing the frame can raise the trace term, which drives the $k/d_\texttt{adv}$ reduction, by at most $1/\rho$ (a factor of 2 for balanced frames), and replaces the sign-averaged correction by the coherent term $\|\Pi_{V_f}D\mu\|_2^2\le(w/\rho k)^2d\,\Delta^2_\texttt{max}$. The scattering heuristic for small $\eta$ therefore transfers to $\eta_{w_1,w_0}$ up to $w\approx\rho\,d_\texttt{adv}k/(3d)$ ($\approx53$ at $d_{\texttt{adv}|\texttt{frame}}=40$ and $\rho=1/2$); beyond that, the coherent term, a sign-coherent shift of every coordinate, can dominate, so $\eta_{w_1,w_0}$ must be measured rather than inferred.

\subsection{Federated LEO Constellations}
\label{sec:fedleoconst}

In LEO mega-constellations, $M$ satellites compute gradients $g_i \in \mathbb{R}^{d_\texttt{grad}}$ and transmit over LDPC protected inter-satellite links (ISLs) to a coordinator. If an adversary controls $B$ of the $M$ ISLs as a MitM and can modify gradients subject to syndrome constraints, the NullSpace attack reappears, as an adversary can replace the codeword $c_i$ carrying $g_i$ with $c_i+\delta$ for $\delta \in \mathcal{N}(H_\texttt{ISL})$. A compromised satellite, by contrast, holds its own ISL key and is a classical Byzantine participant that no link-layer mechanism, AMRCC included, can address.

The defense's success depends on aggregation. FedAvg simply averages the $M$ gradients, which is efficient, but has no protections. Byzantine robust aggregation, however, tolerates a compromised minority. We use coordinate wise median, which stays within the range of the uncorrupted values when fewer than $M/2$ values per coordinate are corrupted.

Because gradient perturbations live in parameter space, we use a projector onto a parameter space subspace rather than an input space $V_f$. We let $V_\theta^{d'_{\texttt{adv}}}(x;\theta)$ be equal to the span of the top $d'_{\texttt{adv}}$ right singular vectors of $J_{\theta \mapsto f_\texttt{score}(x;\theta)} \in \mathbb{R}^{d_{\text{out}} \times d_\texttt{grad}}$ evaluated at a per-round anchor $(x_\texttt{anchor}, \theta_\texttt{global})$, with orthogonal projector $\Pi_{V_\theta}$. This measures targeted damage at the anchor. For untargeted poisoning, the relevant quantity is the unprojected deviation, which corresponds to $\Pi_{V_\theta}=I$ and $d'_\texttt{adv}=d_\texttt{grad}$. Now, $k_g=b \cdot d_\texttt{grad}$ is the gradient side message length.

We first note that FedAvg with just a syndrome check is catastrophically vulnerable under our threat model. A single attacked link can move the global average arbitrarily with full freedom in $\delta_\texttt{info}$, and the syndrome check constrains nothing.

AMRCC does change this. By Lemma~\ref{lem:sphere}, a \textbf{frame-blind} adversary's weight $w$ poison arrives at the receiver as $\pi_i^{-1} \cdot \delta_\texttt{info}$, uniform over $\mathcal{B}_w$. An aimed syndrome-constrained perturbation becomes scattered and uniformly random. The question we seek to answer is thus how the scattered poison survives aggregation, which is different for FedAvg and coordinate median aggregators. Theorems~\ref{thm:perlinkprojpois} and~\ref{thm:coordmedcomp} and Regime~3a are stated for \textbf{frame-blind} link adversaries. For \textbf{frame-observing} ones, Lemma~\ref{lem:strat} gives the same forms with $w/k_g$ replaced by $w/(\rho k_g)$ in the trace terms and with the stratified means of Corollary~\ref{cor:stratenergy} in the coherent terms. 

\begin{theorem}[Per-Link Projected Poison]
\label{thm:perlinkprojpois}
Under keyed permutation with a different key for each ISL, the expected projected energy of one attacked link's receiver-side poison is the hybrid-dimension identity (Theorem~\ref{thm:hybriddim}) with the substitutions $V_f \to V_\theta$, $x_q \to g_{q,i}$, $k \to k_g$, $d \to d_\texttt{grad}$, and $d_\texttt{adv} \to d'_\texttt{adv}$:
\[
\mathbb{E}_{\pi_i}[||\Pi_{V_\theta}DS(g_{q,i})\pi_i^{-1}\!\cdot\delta_\texttt{info}||_2^2] =\frac{w(k_g-w)}{k_g(k_g-1)}c_\texttt{quant}d'_\texttt{adv} +\frac{w(w-1)}{k_g(k_g-1)}||\Pi_{V_\theta}Ds(g_{q,i})||_2^2.
\]
\end{theorem}

\begin{proof}
The receiver-side per-link perturbation $g_i'-g_i = DS(g_{q,i})\pi_i^{-1}\cdot\delta_\texttt{info}$ is the same as the downlink case, so this claim is identical to Theorem~\ref{thm:hybriddim}. \qed
\end{proof}

\begin{theorem}[Coordinate Median Composition]
\label{thm:coordmedcomp}
Assume the $M$ ISL keys are independent, let $\texttt{Agg}$ be the coordinate-wise median, and let $\kappa=1$ be its $\ell_\infty$-Lipschitz constant; the bound holds for any number $B$ of attacked links. Then
\[
\mathbb{E}[||\Pi_{V_\theta}(\texttt{Agg}(g')-\texttt{Agg}(g))||_2^2] \le \kappa^2 B[\frac{w(k_g-w)}{k_g(k_g-1)}c_\texttt{quant}d_\texttt{grad}
+\frac{w(w-1)}{k_g(k_g-1)}||Ds(g_q)||_2^2].
\]
where $\|Ds(g_q)\|_2^2$ denotes the maximum of $\|Ds(g_{q,i})\|_2^2$ over the attacked links.

\end{theorem}

\begin{proof}
Every coordinate-wise order statistic, and hence the median, is 1-Lipschitz in $\ell_\infty$: $|\texttt{Agg}(g')_j-\texttt{Agg}(g)_j|\le\max_{i}|g'_{ij}-g_{ij}|$. Bounding the maximum by the sum over the $B$ attacked links and summing over $j$ gives $\|\texttt{Agg}(g')-\texttt{Agg}(g)\|_2^2\le\sum_{i}\|g'_i-g_i\|_2^2$, and $\Pi_{V_\theta}$ is a contraction. Each term is $\|DS(g_{q,i})v_i\|_2^2$ with $v_i$ uniform on $\mathcal{B}_w$, so Lemma~\ref{lem:quadform} with $A=S(g_{q,i})D^\top DS(g_{q,i})$, for which $\texttt{tr}(A)=c_\texttt{quant}d_\texttt{grad}$ and $\mathbf{1}^\top A\mathbf{1}=\|Ds(g_{q,i})\|_2^2$, gives the bound. \qed
\end{proof}

Here, we note that $d'_\texttt{adv}$ does not flow through the median. The median bounds the full $L_2$ norm of each link's deviation, so the coordinate median carries $c_\texttt{quant}d_\texttt{grad}$, not $c_\texttt{quant}d'_\texttt{adv}$. The dimensional reduction composes with FedAvg because it is linear, but our bound does not carry it through non-linear aggregators. The energy bound alone therefore shows no dimensional advantage for median plus permutation over the median alone. Theorem~\ref{thm:percoord} shows one through a different mechanism, the number of corrupted values per coordinate. We summarize our regimes in Table~\ref{tab:regimes}.

\begin{theorem}[Per-Coordinate Corruption Under Keyed Permutation]\label{thm:percoord}
In one aggregation round, let each of $B$ attacked links carry a \textbf{frame-blind} perturbation of information weight at most $w$ under independent keys, and let each gradient coordinate occupy $b$ bits, so $k_g=b\,d_\texttt{grad}$. In the ideal-permutation world, every coordinate is corrupted on at most $\lceil M/2\rceil-1$ links, so the coordinate-wise median lies within the range of the uncorrupted values at every coordinate, except with probability at most
\[
d_\texttt{grad}\Big(\frac{2eBw}{M\,d_\texttt{grad}}\Big)^{\lceil M/2\rceil}.
\]
The PRF world adds $B(\epsilon_\texttt{PRG}+\epsilon_\texttt{FY})$, one hybrid per key. For a \textbf{frame-observing} link adversary, replace $w$ by $w/\rho$.
\end{theorem}

\begin{proof}
By Lemma~\ref{lem:sphere}, each attacked link's receiver-side flips are a uniform $w$-subset of its $k_g$ bits, so coordinate $j$ is hit with probability $p\le bw/k_g=w/d_\texttt{grad}$, independently across links. With $m=\lceil M/2\rceil$, $\mathbb{P}[j\text{ is hit on}\ge m\text{ links}]\le\binom{B}{m}p^m\le(eBp/m)^m\le\big(2eBw/(Md_\texttt{grad})\big)^m$, and a union bound over coordinates finishes. When fewer than $\lceil M/2\rceil$ of the $M$ values at a coordinate are corrupted, the median lies between uncorrupted order statistics. For a \textbf{frame-observing} adversary, Lemma~\ref{lem:strat} gives $p\le bw/(\rho k_g)$. \qed
\end{proof}

The $B<M/2$ breaking point counts corrupted values per coordinate. Scattering keeps that count near $Bw/d_\texttt{grad}$, so the median's guarantee extends to $B\ge M/2$ attacked links whenever $Bw\ll M d_\texttt{grad}$. In our simulation ($M=40$, $d_\texttt{grad}=96,490$, $w=100$), which applies one permutation over each whole gradient message ($k_g=771,920$ bits), the bound is $\approx10^{-40}$ even at $B=M$. If instead each LDPC frame of a gradient carries its own permutation, the adversary chooses how many flips land in each frame, so Theorems~\ref{thm:perlinkprojpois}-\ref{thm:percoord} apply per frame, with $k_g$ and $d_\texttt{grad}$ replaced by that frame's message length and the coordinates it carries (with all 100 flips in one 4,050-coordinate frame, the bound is still $\approx10^{-14}$).

\begin{table}
\centering
\caption{Characterization of the federated defense as bounds on the root-mean-square projected aggregator deviation for $B$ attacked links ($s_i=s(g_{q,i})$). Row 3b's advantage over row 2 comes from Theorem~\ref{thm:percoord}, not from the energy bound.}
\label{tab:regimes}
\begin{tabular}{@{}clll@{}}
\toprule
& Defense & Provable bound & Note\\
\midrule
1  & FedAvg, no perm.  & $(B/M)\|g_\texttt{atk}\|_2$ (unconstrained) & catastrophic\\
2  & Median, no perm.  & $\|g_\texttt{atk}\|_2$ ($V_\theta$-aimed) & full $V_\theta$ energy possible\\
3a & FedAvg $+$ perm.  & $\frac{1}{M}\sqrt{B\,c_\texttt{quant}d'_\texttt{adv}\frac{w}{k_g}+\frac{w^2}{k_g^2}\big\|\sum_i\Pi_{V_\theta}Ds_i\big\|_2^2}$ & $d'_\texttt{adv}$ composes; coherent term\\
3b & Median $+$ perm.  & $\sqrt{B\,c_\texttt{quant}d_\texttt{grad}\,\frac{w}{k_g}(1+\frac{2w}{k_g})}$ & per-coordinate corruption $\approx Bw/d_\texttt{grad}$\\
\bottomrule
\end{tabular}
\end{table}

For Regime~3a, we write the FedAvg deviation as $\frac1M\sum_{i}X_i$ over the attacked links, with $X_i=\Pi_{V_\theta}DS_iv_i$ independent across links and with mean $\mu_i=\frac{w}{k_g}\Pi_{V_\theta}Ds_i$. Then $\mathbb{E}\|\sum_iX_i\|^2=\sum_i(\mathbb{E}\|X_i\|^2-\|\mu_i\|^2)+\|\sum_i\mu_i\|^2$, and since $\frac{w(w-1)}{k_g(k_g-1)}\le\frac{w^2}{k_g^2}$, Theorem~\ref{thm:perlinkprojpois} gives:
\[
\mathbb{E}\Big\|\frac1M\sum_{i}X_i\Big\|_2^2\le\frac{1}{M^2}\Big[B\,\frac{w(k_g-w)}{k_g(k_g-1)}\,c_\texttt{quant}d'_\texttt{adv}+\frac{w^2}{k_g^2}\Big\|\sum_{i}\Pi_{V_\theta}Ds_i\Big\|_2^2\Big].
\]
The first term is the variance term, through which $d'_\texttt{adv}$ composes. The second is the coherent cross-mean term, which grows toward $(wB/k_g)^2\max_i\|\Pi_{V_\theta}Ds_i\|_2^2$ when the attacked links' gradients align, since $Ds_i\approx-2\,\mathcal{Q}^{-1}(g_{q,i})$ under our quantizer.

Finally, Theorem~\ref{thm:percoord} explains why the coordinate median survives at $B\ge M/2$ attacked links, which we confirm empirically in Section~\ref{sec:fldid}. Its breaking point counts corrupted values per coordinate, and AMRCC keeps that count near $Bw/d_\texttt{grad}$. Against compromised satellites, the classical $B<M/2$ limit stands. In a multi-hop contact graph, $B$ counts the gradients that cross an attacked ISL, which can exceed the number of attacked links, and keys must be end-to-end per satellite rather than per hop, or a compromised relay would hold the keys of every gradient it forwards.

\subsection{Dithering Against Telemetry-Prior Adversaries}
\label{sec:dither}

An adversary may also exploit correlations within telemetry, such as strong autocorrelation, smoothness, or inter-channel structure, to try to recover $\pi_t$ by matching observed patterns to a generative model. In the ideal-permutation world this cannot help an attack because Lemma~\ref{lem:strat} already conditions on exact knowledge of $x_t$, so priors on $x_t$ can reveal at most the stratification that Theorem~\ref{thm:obs} accounts for. That said, information about $\pi_t$ itself could expose the state of a weak generator (as with the LCG in Section~\ref{sec:results}), so we bound it here as defense in depth. We propose dithering, or adding noise $\zeta_t\sim\mathcal{N}(0,\sigma^2_\texttt{dither})$ with $\sigma_\texttt{dither}$ on the order of $\Delta_\texttt{LSB}$ before quantization, a standard way to decorrelate quantization error from the signal~\cite{gray1993dithered}. It randomizes the low-order bit planes while keeping the added error on the order of one LSB. Because the transmitter and receiver share $K$, the dither can be drawn from the PRF, domain-separated from the permutation keystream, and subtracted after dequantization, so the detector's input changes only by quantization and clipping error.

To bound this, we use arrangement information, $I_\sigma:=I(\pi_t;O)=D_{\texttt{KL}}(P_{X_\sigma}||P^{\texttt{sym}}_{X_\sigma})$, where $X_\sigma$ is the dithered quantized frame, $O=\pi_t\cdot X_\sigma$, and $P^{\texttt{sym}}$ is the weight preserving symmetrization of the observation. $I_\sigma=0$ exactly when the observation is exchangeable given its weight. Dithering moves it toward that limit, though with a clipping quantizer and a predictable header it never reaches it.

\begin{theorem}[Dithering Advantage Bound]

Let $\texttt{Adv}_{\mathcal{A}_x}(\sigma)$ be the within frame permutation recovery advantage of a telemetry prior adversary and $\texttt{Adv}_{\mathcal{A}_y}$ be the advantage of distinguishing the real permutations from uniform ones, bounded in Theorem~\ref{thm:permrechad}. Then, with $\phi(z)=\sqrt{z/2}$, we observe:
\[
\texttt{Adv}_{\mathcal{A}_x}(\sigma)\le \texttt{Adv}_{\mathcal{A}_y} +\phi(I_\sigma) \le\epsilon_\texttt{PRG}+(\nu+1)\epsilon_\texttt{FY}+\phi(I_\sigma)
\]
\noindent and $\phi$ is monotone with $\phi(0)=0$, so the bound on $\texttt{Adv}_{\mathcal{A}_x}(\sigma)$ tends to $\texttt{Adv}_{\mathcal{A}_y}$ as $I_\sigma \to 0$.
\end{theorem}

\begin{proof}
    We can use another hybrid argument. $\mathsf{Hyb}_0$ is the game in the ideal-permutation world and $\mathsf{Hyb}_1$ replaces observation $O$ with $O' \sim P^\texttt{sym}$ which is independent of $\pi_t$, so $\texttt{Adv}(\mathsf{Hyb}_1)=0$. To swap, we incur a cost of $\texttt{TV}((O,\pi_t),(O',\pi_t))=\mathbb{E}_\pi [\texttt{TV}(P_{O|\pi},P_O)]$ because $P^\texttt{sym}=\mathbb{E}_\pi[\pi \cdot X_\sigma]$ is the marginal of $O$. By Pinsker and Jensen, this is at most $\sqrt{I_\sigma/2}$. Transferring to the PRG world by the post-processing lemma adds at most $\texttt{Adv}_{\mathcal{A}_y}\le\epsilon_\texttt{PRG}+(\nu+1)\epsilon_\texttt{FY}$. \qed
\end{proof}

To support this, we verified $I(\pi;O)=D_\texttt{KL}(P_X||P^\texttt{sym})$ with brute force for $k=4$ (structured at 0.796 nats, exchangeable at 0, and point mass at $\log {\binom{k}{W}}$). We also verified $\mathbb{E}_\texttt{TV} \leq \sqrt{I/2}$ numerically. Our adjacency and signal mutual information (MI) curves, tractable proxies for $I_\sigma$ at $k=32,400$, also decrease in $\sigma$.

The bound is loose at $\sigma=0$, while the recovery attacks we ran achieve $\approx0$ advantage at $\sigma=0$. At deployable $\sigma\approx\Delta_\texttt{LSB}$, dithering reduces $I_\sigma$ by randomizing the low-order planes, but it cannot drive $I_\sigma$ to zero without adding error well above one LSB, since the high-order planes still carry the signal's structure. It does not need to, because for the attack that matters, Lemma~\ref{lem:strat} and Theorem~\ref{thm:obs} already hold against an adversary who knows $x_t$ exactly. Dithering is defense in depth against leakage about $\pi_t$ should the generator be weak.

\subsection{Implementation}
\label{sec:impl}

\subsubsection{Dataset and Detector Reproduction}

We use NASA's SMAP/MSL telemetry~\cite{hundman2018detecting} with 81 unique channels (54 SMAP, 27 MSL), 509,555 test timesteps, and 105 labeled anomaly sequences. We reproduce Hundman et al.'s per-channel LSTM in PyTorch, rather than the original Keras/TensorFlow, for cleaner autograd through our attacks, matching the released configuration of two LSTM layers of 80 units, dropout 0.3, sequence length $l_s=250$, a dense output of 10 prediction steps, MSE loss, Adam with learning rate $10^{-3}$, batch size 64, and at most 35 epochs with early stopping (with patience 10 and minimum improvement $3\times10^{-4}$) on the last 20\% of training windows in time order. We train each model on its channel's full training file, as the released code does and a deployed system would, rather than on the per-anomaly windows used for the paper's tables. We found two discrepancies with the paper's text. The released configuration predicts 10 steps rather than the paper's $l_p=1$, but its default aggregation keeps only the one-step prediction, so the error stream is built from the one-step prediction alone, which is also our scalar $f_\texttt{score}$. SMAP channels have 25 input features while MSL channels have 55 (one telemetry feature plus 24 or 54 command features), so the models have 86,890 and 96,490 parameters respectively.

Rather than re-implementing, we vendor the published nonparametric dynamic thresholding (NPDT) code (with the Apache~2.0 license), because its released implementation adds mechanisms the paper leaves out, including expansion of every detection by $\pm100$ timesteps, guardrails on the threshold search, a minimum-scale gate, and an inverted-error pass that flags dips as well as spikes. These act alongside the documented mechanisms of thresholds over sliding windows of 2,100 timesteps, smoothing by an exponentially weighted average of span 105, and pruning ($p=0.13$). We also fixed numpy dtype-propagation bugs at six locations that crash the code on current numpy. The algorithm is otherwise unchanged.

Upon investigating the data, we realized it is not confined to $[-1,1]$. 14 MSL channels have training values outside that range, and 11 have test values outside that range. We rescale every channel so that its training range maps to $[-1,1]$ and quantize over that range with $b=8$, so test values that exceed the training range are clipped at the link quantizer’s limits, just as they would be in a communication link designed for normal telemetry. This decision has consequences, affecting which anomalies survive quantization and how hard they are to evade, so Section~\ref{sec:results} reports its sensitivity. We exclude M-6, whose training telemetry is constant and whose test data reaches 258. All our theorems hold in these normalized units, and the factor $(k/d_\texttt{adv})(\Delta^2_\texttt{MSB}/c_\texttt{quant})$ is scale independent.

\begin{table}[t]
\centering
\caption{Evaluation populations. (Referred to in Section~\ref{sec:results}).}
\label{tab:populations}
\small
\begin{tabular}{@{}lp{2.4cm}p{6.5cm}@{}}
\toprule[1.5pt]
Population & Size & Criterion; used for\\
\midrule[1.5pt]
Trained & 80 channels & all but M-6; detector reproduction\\
\midrule
Clean & 25 channels, 27 anomalies & usable channels with $F_{0.5}=1$ on scaled telemetry (every label detected, no false positives; G-7 has three labels); baseline attack\\
\midrule
Attackable & 23 channels, 25 anomalies & clean channels still detected after link quantization (F-2 and S-1 drop out because quantization erases their marginal anomalies, not because they resist attack); NullSpace attack, linear integrity, certificates\\
\midrule
AMRCC cells & 50 & the 25 attackable anomalies $\times$ two attack configurations (base, strong)\\
\midrule
PRG cells & 76 & 19 generators $\times$ 4 Hamming weights, mock one-bit detector\\
\midrule
Jacobian & 96 points, 75 channels & every labeled anomaly on the 52 usable and 23 near-constant channels (all trained channels except the five too short); adversarial subspace\\
\midrule
Recovery & 5 channels & A-1, A-2, D-16, E-7, T-4, plus synthetic signals; within-frame recovery and dithering\\
\midrule
Federated & 1 channel & D-16 (MSL; clean and attackable)\\
\bottomrule[1.5pt]
\end{tabular}
\end{table}

Over the 80 remaining channels, our reproduction scores a pooled precision of 0.795, recall of 0.579, and $F_{0.5}=0.740$ (for standard $F_\beta$ metric with $\beta=0.5$ on pooled sequence-level counts). Hundman et al. report precision 0.875, recall 0.800, and $F_{0.5}=0.71$. The standard formula applied to their precision and recall gives $\approx0.86$, so the $F_{0.5}$ values follow different formulas, and on recall we are very noticeably below them. We investigated this further, finding our contextual-anomaly recall matches theirs (0.694 versus 0.690), while point-anomaly recall is lower (0.493 versus 0.903). We attribute the gap to our full-file training, as 17 of the 28 channels on which our detector flags nothing have near-constant training telemetry, meaning that a model trained on the whole file learns little beyond a constant. We call a channel usable if its training telemetry has standard deviation at least 0.01 and at least 1,000 timesteps. 52 channels qualify (34 SMAP, 18 MSL), while 24 are near-constant and 5 are too short. Table~\ref{tab:populations} lists the populations our experiments use.

\subsubsection{LDPC Infrastructure} We construct the rate-1/2 long-frame DVB-S2 code ($n=64,800$, $k=32,400$) from the address tables of ETSI EN 302 307-1, Annex B~\cite{standard2014digital}, and verify the structural properties the standard specifies: the 226,799 nonzeros, the IRA staircase parity block, the row weights (32,399 rows of weight 7 and one of weight 6) and information-column weights (12,960 of weight 8 and 19,440 of weight 3), and $Hc=0$ for encoded random, all-zero, and unit messages. We build the six other long-frame rates from 1/4 to 3/4 the same way for the rate sweep, and the short-frame code ($n=16,200$, $k=7,200$, nominally rate 1/2 but actually 4/9) as a fast testbed and for belief-propagation decoding. An exhaustive breadth-first search (BFS) from every variable node gives girth exactly 6 for both rate-1/2 codes. For the other rates we searched from 400 sampled nodes, which bounds the girth by 6 at most rates and by 8 at rates 1/4 and 1/3 but cannot rule out shorter cycles elsewhere in the graph. Computing the exact minimum distance is intractable at this length, but a pair search finds a weight-272 codeword, formed by two information bits whose generator columns nearly coincide, so we can safely claim $d_{\min}\le272$.

\subsubsection{The Null Space Basis and Projection Primitives} Because the code is systematic, the basis $B_{\mathcal{N}}\in\mathbb{F}_2^{n\times k}$ of $\mathcal{N}(H)$ has columns $\texttt{LDPC-enc}(e_i)$. Its parity block $P$ is dense (single-bit codewords have weight 8,026 to 27,597), so rather than storing $B_{\mathcal{N}}$ we apply it by encoding. This allows us to instead store bit-packed $P$ which takes 131MB and 0.34s to construct. We verified $HB_{\mathcal{N}}=0$ exhaustively by encoding all 32,400 unit vectors independently of the packed $P$, and $\texttt{rank}(B_{\mathcal{N}})=k$ from its identity top block. Independently, Gauss-Jordan elimination gives $\texttt{rank}(H)=32,400=n-k$ (taking 30 minutes on one core), so $\dim\mathcal{N}(H)=k$. On the short code, the null space found by elimination and the encoder's columns span the same 7,200 dimensional space. The $\mathbb{F}_2$ normal-form matrix $B_{\mathcal{N}}^\top B_{\mathcal{N}}$ of the short code has rank 7,199 of 7,200, so it is singular, confirming the concerns of Section~\ref{sec:attack} that the normal-form projection cannot be relied on. All reported attacks therefore project by re-encoding the information part of the perturbation (taking 37ms per frame), which preserves every information-bit flip. We use the low-weight codeword library only in the weight analysis.

\subsubsection{Attack Implementation}
First, we built a baseline attack. As NPDT is not differentiable, our inner optimizer uses a differentiable surrogate while the real NPDT decides success. We call the anomaly missed if no detected sequence overlaps its label at any point. The surrogate recomputes the smoothed error stream with NPDT's averaging, matching NPDT's stream to within $10^{-6}$. It also minimizes a two-sided hinge that pulls the in-label error toward the channel's normal level $\bar e$, the median smoothed error outside the attacked region, with a weak floor at the 10th percentile. Minimizing the raw residual instead fails because NPDT's threshold is relative and falls with the residual, and the inverted-error pass flags the resulting dip. Each perturbation is one telemetry tensor shared by every window that reads it, and is confined to $[a_0-l_s-100,\,a_1+100]$ for a label $[a_0,a_1]$. We do not modify the commands in any way. We optimize with momentum PGD (MI-FGSM) and a decaying step from successive starts (an interpolation that removes the anomaly, zero, and random), keep the best iterate, and polish with a random search over contiguous time segments in a similar style to the Square Attack, gated by the real NPDT. Budgets are $L_\infty$ bounds in units of $\Delta_\texttt{LSB}=2^{-7}$ (so $2^{-3}$ is 16 LSB), on an octave grid from 0.5 to 128 LSB, extended to 4,096 LSB for channels not evaded by 128. Next, four steps of geometric bisection give each channel's minimum-evasion budget. We run a base configuration (60 PGD iterations, 3 starts, 200 random-search iterations) everywhere and a strong one (150 PGD iterations, 5 starts, 400 random-search iterations) when the base configuration can't find an evasion. We measure stealth against each channel's clean standard deviation $\sigma_\texttt{clean}$ and 5-95 percentile range, computed with the anomaly and its $\pm100$-step buffer excluded. We can thus call an evasion sub-noise if its minimum budget is below $\sigma_\texttt{clean}$. This attack operates on scaled telemetry before link quantization. The $\epsilon$-free oracle replaces the attacked region with the detector's own autoregressive one-step forecast with each step fed back as input, so the residual is self-consistent and the smoothed error falls to its normal level. This oracle is unbounded and serves as a ceiling.

Next, we implement the NullSpace attack. We run the same optimizer on the receiver's dequantized telemetry $\tilde x=\mathcal{Q}^{-1}(\mathcal{Q}(x))$, gate every success on the telemetry snapped to the quantization lattice, and, with $\tilde\delta$ the optimizer's continuous perturbation, set $\delta_\texttt{info}=\mathcal{Q}(\tilde x+\tilde\delta)\oplus\mathcal{Q}(x)$ and $\delta=\texttt{LDPC-enc}(\delta_\texttt{info})$. This is Algorithm~\ref{alg:nullspacepgd} with exact re-encoding, but with lines 7-9 replaced by a continuous step and a snap to the lattice. Because the syndrome constraint removes no freedom over information bits, both forms search the same space of information-bit patterns, and snapping adds at most $\Delta_\texttt{LSB}/2$ to the $L_\infty$ budget. We implemented the bit-domain step as well, but its gradient lift is exact only for linear losses (for nonlinear losses its error reached 82\% on MSB flips in our tests), so we report the continuous form. Since the quantizer spans 256 LSB, budgets of 256 LSB or more leave every coordinate free. This is the bit-budget model of our theorems, in which only the information weight limits the attacker. Each 100-step window of $\delta_\texttt{info}$ occupies one channel slot of a 32,400-bit frame, with zeros elsewhere, for computing syndromes and on-air weight. The naive control injects the same information bits with no parity, $[\delta_\texttt{info};0]$, whose syndrome $H[\delta_\texttt{info};0]$ was nonzero in every case. Decoding is noiseless here, since a codeword perturbation decodes exactly. We evaluate channel noise separately. To quantify the price of an evasion, we rerun each attack at its minimum-evasion budget, keep only the samples with the largest effect, and find the smallest number of samples that still evades.

To illustrate the failure of linear integrity, we draw a secret $H'\in\mathbb{F}_2^{16,200\times64,800}$ uniformly from a logged seed (it has full row rank), behind an oracle returning $H'x$. We recover it three ways: (1) by chosen unit queries at full size (read-out, no inversion), (2) by uniformly random queries at $n'\in\{256,512,1024,2048\}$ (1,000 trials each, measuring the probability that they span, whose limit does not depend on $n'$, and recovering $H'$ whenever they do), and (3) by clause~(a) inversion $H'=SX^{-1}$ at full size, with $X$ a random unit lower-triangular matrix so that one $O(n^3)$ inversion suffices (a uniform $X$ is invertible with probability only $\approx0.289$). We build the stacked kernel without forming $[H;H']$, as every $\delta\in\mathcal{N}(H)$ is $\texttt{LDPC-enc}(v)$, so $\mathcal{N}([H;H'])=\texttt{LDPC-enc}(\mathcal{N}(M'))$ with $M'=H'G_\texttt{LDPC}\in\mathbb{F}_2^{16,200\times32,400}$. $M'$ has rank 16,200, so the combined kernel has dimension 16,200, which a separate elimination of the stacked $48,600\times64,800$ matrix confirms. For each window we solve for $v\in\mathcal{N}(M')$ that equals $\delta_\texttt{info}$ on the target slot. The restriction has full rank 800, so a solution always exists. The target detector therefore sees exactly the NullSpace attack's perturbation and inherits its verdict, which we confirm end to end on A-2. The rest of $v$ is forced collateral on other slots.

\subsubsection{Keyed Codec and Estimators}

Our implemented codec composes frame packing, the keyed permutation over all $k=32,400$ message bits, and the LDPC encoder. We use ChaCha20 with a 256-bit key and Durstenfeld's in-place Fisher-Yates shuffle, drawing each index from 64 bits of keystream reduced modulo the remaining range. $L=64$ makes the defect $k^2/2^{64}\approx2^{-34}$, whereas $L=32$ would give $\approx2^{-2}$. Frame $t$ draws its keystream from ChaCha20 block $8192t$ onward, beyond the 4,050 blocks a frame consumes, so frames never share keystream. A transmitter-side counter never reuses $t$ and a receiver-side sliding window rejects replays, so no $\pi_t$ is used twice. Tests confirm that decoding inverts encoding exactly, that every permuted message encodes to a codeword, and that the shuffle is uniform (total variation within sampling noise at $k=6$, and $\chi^2$ tests of where positions land and fixed-point counts at $k=32,400$). In our simulation, the receiver knows $t$ and the permutation covers all $k$ bits. In deployment, $t$ travels unencrypted in a fixed counter field separate from the permutation, which then acts on $k-|t|$ bits and changes our bounds only through $k$. The receiver needs no synchronization search after frame loss. Tampering with the counter only makes the receiver un-permute under an unrelated $\pi_{t'}$, a gross corruption rather than an evasion, and replays are rejected by the anti-replay window.

We evaluate AMRCC on the 50 cells of Table~\ref{tab:populations}, rerunning the NullSpace attack at 1, 2, and 4 times each anomaly's minimum-evasion budget and reporting the worst case for the defender. We use three arms which see the same perturbation: (1) an oracle knows $\pi_t$ and pre-composes it, which reproduces the undefended attack and gives an upper bound. (2) a \textbf{key-blind} arm draws each window's receiver-side perturbation uniformly from the Hamming sphere over the whole frame, as Lemma~\ref{lem:sphere} prescribes (500 draws). (3) a transplant arm applies real ChaCha20 Fisher-Yates permutations under 100 random keys. Success is dependent on the real NPDT missing the target anomaly. Flips that land in other channels' slots are collateral, and we do not run those channels' detectors.

We estimate $\eta_w$ for a target anomaly by drawing $w$ positions uniformly from the target channel's bits within the anomaly's attacked region (every frame it spans, every bit plane), flipping them, dequantizing, running the full LSTM and NPDT, and recording whether the anomaly is missed. We use 300 draws per weight on the grid $w\in\{1,4,16,32,64,128,256,512\}$ with two-sided 95\% Clopper--Pearson intervals, and count an anomaly only if it is detected on the clean quantized stream. Here, $w$ counts flips that reach the target channel. A \textbf{frame-blind} attacker spending $w_f$ information bits on a frame places a hypergeometric number $m\le w_f$ of them, $0.025w_f$ on average, in that channel's 800-bit slice, uniformly by Lemma~\ref{lem:sphere}, so the frame-level robustness at $w_f$ averages channel-level values at $m\le w_f$, and dilution within a frame makes our curves conservative. Spreading the flips uniformly across frames, however, does not cover an attacker who concentrates its weight on a few frames. We compute $r_\texttt{cert}$ from the point estimates, with the downward-closed definition of Section~\ref{sec:codesmooth}.

To isolate $\epsilon_\texttt{PRG}$, we run 19 permutation generators through a harness that plays the game of Section~\ref{sec:amrcc} literally (the deployed generator, a reimplementation of ChaCha20 at 20, 8, 4, 2, and 1 rounds, Fisher-Yates driven by an LCG or by biased bits, truncated keyspaces down to a single key, windowed local shuffles, and the identity). The detector is a mock that reads one bit, so $\eta_w=w/k$ exactly. With $k=800$ and $w\in\{1,8,32,128\}$ this gives 76 cells, each estimated from 2,000 permutations. $\texttt{Adv}_a$ is the \textbf{key-blind} win rate against the worst-case target bit, and $\epsilon_v$ is measured from support frequencies with its Monte Carlo floor subtracted. We also separate predictability, measured by repeated permutations across keys, from non-uniformity.

For the adversarial-training comparison, we retrain the detectors of D-1 and M-3, the only anomalies whose key-blind defended success exceeded 5\%, with Madry PGD on the telemetry feature only ($L_\infty$ budget $2^{-3}$, step $\epsilon/4$, 40 steps, random start). We keep the frozen model's architecture, data, and seed, and stop early on adversarial validation loss.

For the within-frame recovery attacks of Section~\ref{sec:dither}, we search for permutations that maximize bit-run smoothness by simulated annealing, run a ceiling attacker that is told which bits belong to which coordinate and bit plane and must recover only their order, and compare both against a coordinate-blind placement baseline. We score bit accuracy relative to a random permutation, and the fraction of MSB coordinates recovered, on frames of 800, 7,200, and 32,400 bits (the last with a 400-bit all-zero header) taken from the end of each channel's test stream where it is long enough, and on synthetic random-walk frames of 64, 256, and 1,024 bits, under non-subtractive Gaussian dither with $\sigma\in\{0,0.05,0.1,0.25,0.5,1\}\,\Delta_\texttt{LSB}$.

For the adversarial subspace, we compute $J_{f_\texttt{score}}$ at the window predicting each anomaly's first timestep, by autograd in evaluation mode (with cuDNN disabled for the backward pass, which it does not support in that mode), restrict it to the 250 telemetry inputs, and take $d_\texttt{adv}$ as $\texttt{tr}(\Pi_\texttt{tel}\Pi_{V_f})$ over the 100 steps nearest the prediction, which are the steps a frame carries. We check Theorem~\ref{thm:hybriddim} by Monte Carlo at frame scale ($d=100$, $k=800$) at weights $w\in\{1,8,32,100\}$, with 20,000 draws each.

\subsubsection{Federated Simulator} 

We use a simplified Walker-delta constellation of 5 planes of 8 satellites (40 total) on circular orbits at 53$^\circ$ inclination and 550 km, with an inter-satellite contact graph gated by range (at most 5,000 km) and Earth line of sight, which gives a sparse connected graph of 66 links. The experiments model aggregation as a star, with each satellite's gradient reaching the coordinator over its own link, so $B$ counts attacked links (Section~\ref{sec:fedleoconst}), and the contact graph is not used for routing. We federate the D-16 detector (MSL, $d_\texttt{grad}=96,490$), initialized from its trained weights. For 20 rounds, every satellite takes one full-batch SGD step (learning rate $10^{-2}$) on its own overlapping slice of D-16's test stream, each slice long enough for at least 32 windows, and the stream's final 600 steps are held out. Without the permutation, an attacked link replaces its satellite's gradient with a vector of $L_2$ norm 50 pointing against the mean honest gradient, modeling a MitM that rewrites the frame, which the syndrome check cannot prevent. With it, the attacked link's gradient passes through the keyed channel. It is scaled to $[-1,1]$ by its own minimum and maximum, which we assume arrive intact, quantized with $b=8$ into $k_g=771,920$ bits, and permuted under an independent key per link, and the adversary flips $w=100$ information bits per round, which arrive scattered. We report the MSE of the aggregated model on the held-out steps, divided by that of the initial trained model, and the fraction of D-16's labeled anomalies the detector still catches. We compare FedAvg and coordinate-wise median, and also implement Krum, which we validate on known Byzantine cases but do not sweep.

\subsubsection{Link-Level and Timing Evaluation}
We decode with a vectorized min-sum belief-propagation decoder on the short code's $H$, with Binary Phase Shift Keying (BPSK) over AWGN, rate 4/9 in the $E_b/N_0$ conversion, early termination on a zero syndrome, and at most 50 iterations. We compare block error rates with and without the permutation at six $E_b/N_0$ values from 1.0 to 3.5 dB (200 frames each), measure $\epsilon_\texttt{dec}$ as the decoding failure rate over 400 frames at each of 3.0 and 3.5 dB, and run the full pipeline end to end on D-16 at 3.5 dB (telemetry, quantization, a uniformly random per-frame permutation of each 7,200-bit short-code message, AWGN, BP decoding, inverse permutation, dequantization, detection). For the uplink, we quantize a synthetic 5,000-parameter vector with entries drawn from $\mathcal{N}(0,0.1^2)$ using the same per-vector scaling and 8-bit quantization, and compare 300 MSB flips on the coordinates with the largest sensitivity magnitude, without the permutation, against 300 flips scattered by the keyed permutation, measuring targeted damage as the squared projection of the error onto a standard Gaussian sensitivity vector. We time the codec with a numba-compiled Fisher-Yates. For relative overhead, we assume software LDPC decode times of 5-50ms per frame, which we did not measure.

\section{Results and Discussion}
\label{sec:results}

\subsubsection{Blinding the Watchdog} We first attack the unprotected detectors, treating evasion as stealthy false-data injection with the attack of Section~\ref{sec:impl}. Standard FGSM and PGD on the raw one-step residual reduced it about $2.5\times$ but caused almost no misses, because NPDT's threshold is relative. The baseline-matching attack, by contrast, evades widely. Of the 25 clean channels, 11 evade with a sub-noise budget, below the channel's own clean standard deviation, and 18 evade with a budget inside the channel's clean 5-95 percentile range. Minimum budgets run from 1 LSB (M-3) to 1,649 LSB (E-7), and at the $L_\infty$ budget of $2^{-3}$ (16 LSB), 6 of the 25 channels (24\%) evade. Only D-1 and P-2 resist every budget up to 4,096 LSB, because their clean error peaks stand far above the channel's normal level. The $\epsilon$-free oracle still evades all 27 anomalies, including theirs, so this resistance is a budget limit rather than structural robustness. The oracle shows what an unconstrained link adversary can do. The bounded results quantify evasion that keeps the telemetry plausible, which matters because deployed watchdogs coexist with out-of-limit alarms and operator inspection~\cite{hundman2018detecting}.

\subsubsection{The NullSpace Attack and its Costs}

On every attacked frame of every attackable channel, the NullSpace perturbation passed the syndrome check, while the naive control carrying the same information bits was flagged, with syndrome weights of roughly 1,300 to 2,600. Because the syndrome constraint removes no freedom over information bits (Section~\ref{sec:attack}), the NullSpace attack matches the baseline. At the $L_\infty$ budget of $2^{-3}$, 6 of the 23 attackable channels (26\%) evade, against 24\% before quantization. Without a per-coordinate cap, the bit-budget model of our theorems, all 23 evade, with minimum budgets from 0.5 to 245 LSB, below the 256 LSB full scale. The quantized $\epsilon$-free oracle evades all 25 attackable anomalies.

Quantization does change how individual channels behave. D-1, which resisted 4,096 LSB before quantization, now evades at 0.5 LSB. Its anomaly reaches 8.5 in normalized units, far beyond the training range $[-1,1]$, so the link quantizer clips it, and its clean error peak falls from 4.89 to 0.31. P-2 likewise evades at 40 LSB. Quantization can also erase marginal anomalies entirely, as with F-2 and S-1 (Table~\ref{tab:populations}). We therefore swept the quantizer range from 1 to 16 times the training range on five clipping-affected channels. This widening of the range removes the effect caused by clipping. D-1's minimum budget rises from under one clean standard deviation to between 56 and 113, and P-2 no longer evades within our budgets. F-5 and M-7 harden partially (from 8.6 to 17 and from 16 to 32 standard deviations). M-5, by contrast, stays between 0.2 and 0.4 standard deviations at every range, so its weakness is intrinsic rather than an artifact of clipping. Clean detection held at every range.

On air, the parity floor sets the cost of evasion. Because DVB-S2's parity map $P$ is dense, information patterns of more than a few dozen bits carry about $(n-k)/2=16,200$ parity flips. Accordingly, the per-frame on-air weight at the evasion threshold lay between 15,444 and 16,671 bits (median about 16,370) on 22 of the 23 channels. Meanwhile, the number of perturbed samples needed to evade varied about $50\times$ (50 to 2,725 samples, or 771 to 9,907 information bits). The exception, M-7, evades with 50 samples and sits below the floor at 11,620 bits. For $\mathcal{A}_1$, the on-air cost of evasion is therefore set by $(n-k)/2$, not by the minimum distance $d_{\min}\le272$. Low-weight codewords exist, but their information patterns are fixed, so they cannot implement the flips the gradient asks for.

Finally, the undefended attack is blind to the code, as Section~\ref{sec:attack} predicts. Because the attack never uses $H$, the same information-bit perturbation evades on all 23 channels at every long-frame rate from 1/4 to 3/4. It always passes the syndrome check while the naive control is flagged. Only the parity floor changes with rate, from 24,300 bits at rate 1/4 to 8,100 at rate 3/4. The codes' structure varies across these rates (sampled girth 6 to 8, spectral expansion $\sigma_2$ from 0.70 to 0.90, $d_{\min}$ upper bounds from 137 to 407), but success does not. Quantization resolution doesn't matter much either. On the 16 in-range evaders, minimum budgets measured in clean standard deviations change by at most 0.3 across $b\in\{4,6,8,12,16\}$, because the required injections are far larger than one quantization step. The one exception is that coarse quantization at $b=4$ erases M-3's marginal anomaly entirely. Structure is invisible to the undefended attack, so what matters is the signal's magnitude relative to the channel's noise.

\subsubsection{The Failure of Linear Integrity}
\label{sec:failemplinint}

We recover the secret $H'\in\mathbb{F}_2^{16,200\times64,800}$ with all three readings of Theorem~\ref{thm:notsafe}. With $q=n$ chosen unit queries, read-out recovers $H'$ exactly in 21.6 seconds on a laptop, with no inversion. With $q<n$, $2^{m'(n-q)}$ matrices are consistent with every observation ($2^{16,200}$ at $q=n-1$), and we exhibit matrices that agree on all observed queries but differ on an unobserved column. For uniformly random queries at $n'\in\{256,512,1024,2048\}$, the empirical probability of spanning at $q=n'$ was 0.268 to 0.315, consistent with $(1/2;1/2)_\infty\approx0.2888$. At $q=n'+7$ it was 0.988 to 0.995, against the exact 0.992, and whenever the queries spanned, recovery was exact. Clause~(a) inversion, $H'=SX^{-1}$ at the full $n=64,800$, recovered $H'$ exactly in 4.3 hours, the cost of one $O(n^3)$ inversion.

Against the stacked $[H;H']$, the NullSpace attack projected into the combined kernel passed both checks on every window and evaded on all 23 channels, exactly as without $H'$. As a control, the unprojected NullSpace perturbation was flagged by $H'$ on every window (median syndrome weight 8,052 on A-2). The only cost is collateral. Cancelling the 16,200 checks that $H'$ adds generically takes about 16,200 information positions outside the target slot, roughly 20 more slots, about half of which flip. This matches what we measure, the solutions disturbed a median of 21 of the 40 channel slots, about 8,094 information bits per frame, on every channel. On A-2, 12\% of the collateral flips land on MSB planes, so other channels see MSB-sized excursions. Static linear integrity, public or secret, can be bypassed, and the tell is magnitude, not parity.

\subsubsection{AMRCC Effectiveness}
\label{sec:amrcceffectivness}

With AMRCC enabled, the perturbation scatters over all $k=32,400$ bits by Lemma~\ref{lem:sphere}, so only $800/32,400\approx0.025$ of its weight lands in the target slot. The measured slot weight matched this in every cell (on A-2, 30.2 bits against a predicted 29.7). These results are for the \textbf{frame-blind} adversary of Theorem~\ref{thm:amrccsec}, and are a necessary consequence of its construction. By Lemma~\ref{lem:sphere}, the receiver-side perturbation of any \textbf{frame-blind} attack, however adaptively optimized (e.g. with expectation over transformation~\cite{athalye2018obfuscated,tramer2020adaptive}), is uniform within each frame given the weight placed there. Its success therefore depends only on how much weight it places in each frame. Across the 50 anomaly-configuration cells, defended success had a mean of 2.64\% and was below 5\% on 46 cells, most of them near 0\%, while the oracle evaded in every cell. Rerunning at up to four times each anomaly's minimum-evasion budget did not raise success. The NullSpace perturbations still passed the syndrome check, so the permutation, not the code, is what stops them. The transplant arm, which uses real ChaCha20 Fisher-Yates permutations, agrees with the key-blind arm on average (2.82\% against 2.64\%) and on D-1 (57.0\% against 56.6\%). Individual marginal cells differ by a few points (for M-5, 7\% against 1.6\%), which we attribute to the transplant arm's 100 keys.

The four cells above 5\% are D-1 (57\% in both configurations) and the two M-3 cells (about 7\%). D-1's anomaly spans 33 frames, so even after dilution its slice receives about 165 scattered flips in total, and under that many random flips its detector misses the anomaly 57\% of the time. When the detector's robustness to random flips is poor, the permutation cannot compensate, as Theorem~\ref{thm:amrccsec} predicts.

\subsubsection{PRG Quality Reductions}

We ran the 19 permutation generators of Section~\ref{sec:impl} through the security game. For each, we measured the key-blind success $\texttt{Adv}_a$ against $\eta_w=w/k$, and the induced support distance from uniform, $\epsilon_v=\frac{1}{2w}\sum_i|\mathbb{P}[i\in\texttt{supp}(v)]-w/k|$, which is the quantity Lemma~\ref{lem:sphere} controls. The frequency with which the target bit is hit is itself a distinguisher, so the $\epsilon_\texttt{PRG}$ term of Theorem~\ref{thm:amrccsec} must cover any excess $\texttt{Adv}_a-\eta_w$. These cells show which weaknesses make that term large.

Keystream weaknesses did not. ChaCha20 reduced to 2 or more rounds, the LCG, and every biased-bit generator stayed at the deployed generator's level, with $\epsilon_v$ near its Monte Carlo floor. Fisher-Yates reduces each keystream word modulo the remaining range, which plausibly absorbs these weaknesses. Permutation-level defects did make the term large. One-round ChaCha20 ($\epsilon_v$ 0.53 above the floor, $\texttt{Adv}_a=0.64$) and windowed local shuffles ($\texttt{Adv}_a$ from 0.025 to 0.51 as the window shrinks from 64 to 2) fail through non-uniformity. Truncated keyspaces fail mainly by repeating permutations ($\texttt{Adv}_a$ from 0.008 with $2^{10}$ keys to 1.0 with a single key), and the identity matches the oracle at 1.0.

These cells measure statistical uniformity against a key-blind adversary, on 800-bit frames with a mock one-bit detector. This, however, is not to say that weak generators are secure. A generator whose state is recoverable from its outputs, such as an LCG, lets an adversary who observes frames with partially predictable telemetry predict $\pi_t$, after which the key-knowing oracle bound (100\%) applies. Theorems~\ref{thm:amrccsec} and~\ref{thm:permrechad} therefore require a cryptographic PRF, and we deploy full ChaCha20.

\subsubsection{Within-Frame Recovery and Dithering}

Without dither, within-frame recovery fails. The simulated-annealing attacker's bit accuracy averaged 1.001 times that of a random permutation (at most 1.078). The fraction of MSB coordinates it recovered averaged 1.07 times chance, with the largest (2.75 times on E-7), being 2 to 3 hits and within sampling noise. The coordinate-blind placement baseline raises bit accuracy to 1.05 times random on average without identifying any coordinate. Even the ceiling attacker, told which bits form each coordinate and bit plane, recovers only a coarse ranking of magnitudes (Spearman correlation 0.19 to 0.43 on real frames, up to 0.88 on short synthetic frames). Annealing finds arrangements smoother than the true one, and at the largest frame size the search is budget-limited, so these figures are lower bounds on what a stronger search could recover. Dither does not change these results. Meanwhile, the mutual-information proxies for $I_\sigma$ fall from 1.32 to 1.12 nats (adjacency) and from 4.42 to 2.72 nats (signal) as $\sigma$ grows from 0 to $\Delta_\texttt{LSB}$. The cost of our non-subtractive dither depends on the channel's variance. It raised the reconstruction noise floor of the real channels by 0.71\,dB on average at $\sigma=0.25\Delta_\texttt{LSB}$ and by 4.37\,dB at $\Delta_\texttt{LSB}$, but is essentially free on high-variance channels such as E-7. Detection was preserved at every $\sigma$ on D-16 and E-7, the two channels where we checked it. The subtractive dither of Section~\ref{sec:dither} would leave only quantization and clipping error.

\subsubsection{Certified Robustness}

We estimate $\eta_w$ for each of the 25 attackable anomalies as described in Section~\ref{sec:impl}, with two-sided 95\% Clopper--Pearson intervals that are not corrected across the eight weights. Because $r_\texttt{cert}$ is computed from point estimates on the tested grid, it estimates the certified radius rather than certifying it statistically, and it assumes $\eta_w$ stays below $\tfrac12$ between grid points. On 20 of the 25 anomalies, $\hat\eta_w\le0.04$ at every tested weight up to 512, and the median of $\max_w\hat\eta_w$ is 0.003, about one miss in 300 draws. At this sample size $\eta_w$ is resolved only to about one percent (the upper limit for no misses in 300 draws is 1.2\%), so certifying a small mission-critical $\tau$ (Section~\ref{sec:codesmooth}) would need more draws. The $\tau=\tfrac12$ radius is at least 50 on 24 of the 25 anomalies. The exception is D-1, with $r_\texttt{cert}=16$, whose $\hat\eta_w$ crosses $\tfrac12$ at about 32 flips. Four more anomalies, M-3, M-4, M-5, and T-12, reach $\max_w\hat\eta_w\ge\tfrac12$ only beyond 128 flips ($r_\texttt{cert}\ge128$). Their anomalies span one to three frames, so a \textbf{frame-blind} attacker delivers only about 5 to 25 scattered flips to their slices, and their defended success is at most 6.8\%. Measured at each anomaly's realized slot weight, $\hat\eta$ tracks the defended success (M-3: 0.056 against 0.068), far below $\max_w\hat\eta_w$ (0.87 for M-3). Consistent with Theorem~\ref{thm:amrccsec}, defended success never exceeded $\max_w\hat\eta_w$ on any of the 25 anomalies, and D-1, the only anomaly with $r_\texttt{cert}$ below 50, is also the only one on which defended success is large.

\subsubsection{Adversarial Subspace Dimensions}

We computed the detector Jacobian at the 96 anomaly points on the 75 channels of Table~\ref{tab:populations}. Because each detector's score is a scalar one-step prediction, its Jacobian is a single row and $V_f$ is one-dimensional, so $d_\texttt{adv}\le1$ per detector by construction. The measured value was 1.000 at every point, because the gradient lies entirely within the 100 steps nearest the prediction, which are the steps a frame carries. On the points we profiled, about 96\% of its energy is in the last 10 steps, and none is more than about 150 steps back. With 40 channels per frame, $d_{\texttt{adv}|\texttt{frame}}$ is at most 40, reached when every channel's frame holds the steps nearest its prediction. This gives a reduction factor of about $(32,400/40)(3/4)\approx600$, within the 243 to 972 range of Section~\ref{sec:codesmooth}. Monte Carlo estimates of the projected energy agreed with the signed identity of Theorem~\ref{thm:hybriddim} to within 20\% in all 384 point-weight cells. A detector with a multi-output score could have a larger $d_\texttt{adv}$, and so a smaller reduction factor.

\subsubsection{Federated Defense in Depth}
\label{sec:fldid}

On D-16 with $M=40$ satellites, we attack $B$ links with $B/M\in\{10\%,30\%,50\%\}$ and compare against clean federated training ($B=0$), which brings the held-out MSE to 0.96 (FedAvg) and 0.93 (median) of the initial model's. Without the permutation, the syndrome check lets each attacked link rewrite its gradient. FedAvg then collapses at every tested fraction (MSE ratios from $4.4\times10^3$ at 10\% to $3.6\times10^5$ at 50\%) and misses D-16's anomaly. The coordinate median stays near its clean value at 10\% and 30\% (0.94 and 0.97) but collapses at 50\% ($5.7\times10^5$), where $B=M/2$ and the honest values no longer control the median. With the keyed permutation, the adversary can no longer aim, and its $w=100$ flips per link per round arrive scattered. Both aggregators then match clean training at every fraction, including 50\% (MSE ratios 0.958 for FedAvg and 0.929 for the median), and the anomaly is caught in every cell. The two arms are not at equal budget, since the syndrome check permits an arbitrary rewrite while the permutation leaves only scattered flips, and this difference is the defense. For FedAvg the result reflects the energy bound of Table~\ref{tab:regimes} at $w=100$, and it is budget-dependent. An untargeted adversary can raise $w$ until the variance term of the expected squared deviation, $(B/M^2)\,c_\texttt{quant}d_\texttt{grad}\,w/k_g$, rivals the honest update. For the coordinate median the result reflects Theorem~\ref{thm:percoord}. The $B<M/2$ breaking point counts corrupted values per coordinate, and scattering keeps that count near $Bw/d_\texttt{grad}\approx0.02$ even when half the links are attacked, far below the 20 needed to move the median. This extends the median's robustness against link adversaries to $B=M/2$, the largest fraction we tested, and Theorem~\ref{thm:percoord} predicts that it continues while $Bw\ll Md_\texttt{grad}$. Against compromised satellites, which hold their own keys, the classical limit stands.

\subsubsection{Deployment Evaluations}
\label{sec:timingg}

By Theorem~\ref{thm:ldpcworks}, the permuted message is a codeword of the same code, so on a position-symmetric channel AMRCC should leave the error rate unchanged. With the min-sum BP decoder on the short code, the block error rates with and without the permutation had overlapping Clopper--Pearson intervals at all six $E_b/N_0$ values (largest gap 0.005), consistent with zero link overhead. With channel noise, $\epsilon_\texttt{dec}$ is the decoder's frame error rate, which AMRCC does not change. We observed no failures in 400 frames at each of 3.0 and 3.5\,dB (one-sided 95\% upper bound $\approx0.75\%$). End to end on D-16 at 3.5\,dB, all three frames decoded without bit errors and the anomaly was still detected.

For the uplink, the permutation's benefit lies in targeting rather than magnitude, because each flip of a quantized parameter has a bounded effect. On the synthetic 5,000-parameter vector, 300 scattered flips did 15 times less targeted damage than 300 aimed MSB flips (0.00134 against 0.0198), while their $L_2$ norm was only 2.3 times smaller.

The keyed permutation, including keystream generation, the shuffle, and applying the permutation at both ends, takes 0.54\,ms per frame on a laptop (timings are indicative). That is 1.1\% of a 50\,ms software LDPC decode, 2.7\% of a 20\,ms decode, and 10.8\% of a 5\,ms decode, so it stays below 5\% for decodes longer than about 11\,ms. As keystream generators for the shuffle, which consumes $(k-1)L$ bits (about 259,200 bytes) per frame at $L=64$, ChaCha20 and AES-256-CTR take 0.093 and 0.099\,ms. HMAC-SHA256 in counter mode takes 19.7\,ms (about 200 times longer), since each invocation yields only 32 bytes. These figures compare PRF choices for AMRCC, not AMRCC against a MAC (Section~\ref{sec:compothercrypto}).

Adversarial training complements AMRCC. We retrained D-1 and M-3 (Section~\ref{sec:impl}) at a one-time cost of about 15 and 9 minutes of GPU time, with no inference overhead. On both, the undefended NullSpace attack no longer evades at up to four times its original minimum budget, and the anomaly is still detected on clean telemetry. On D-1, $\max_w\hat\eta_w$ fell from 0.74 to 0.00 and $r_\texttt{cert}$ rose from 16 to 512, the largest weight tested. M-3 shows the limit of training against an $L_\infty$ ball for a Hamming-weight guarantee. Its $\max_w\hat\eta_w$ fell only from 0.87 to 0.76, and its $r_\texttt{cert}$ dropped from 128 to 32, because $\hat\eta_w$ now crosses $\tfrac12$ at a smaller weight. Training bounds perturbations inside the 16 LSB ball, while $\eta_w$ includes MSB flips far outside it. M-3 remains safe in practice, since its short anomaly receives only about 15 scattered flips, below its new $r_\texttt{cert}$. The permutation thus protects the majority of channels, whose $\eta_w$ is small, at negligible cost, and adversarial training addresses the few where $\eta_w$ is large, though not uniformly. 

\subsubsection{Limitations}
We assume proper key management, rotation, and hardware protection of $K$, that $f$'s weights are fixed and trusted, and that ChaCha20 is a secure PRF, which is a standard conjecture rather than a proof. Denial of service, compromised satellites (as opposed to compromised links), side channels, and quantum adversaries are out of scope. AMRCC protects the detector's decision, not the telemetry bits, and raises no tamper alarm, so where authentication is available it should be composed with AMRCC (Section~\ref{sec:compothercrypto}).

AMRCC's protection is only as good as $\eta_w$. When $\eta_w$ is large, as for D-1, AMRCC must be paired with adversarial training or a magnitude check. Theorem~\ref{thm:codesmooth} certifies a probability over the per-frame key rather than a guarantee for every key, so a single unlucky frame can be misclassified, and our $r_\texttt{cert}$ values come from point estimates on a weight grid. We estimate $\eta_w$ only at labeled anomalies, while Theorem~\ref{thm:amrccsec} takes a supremum over all inputs, and our estimator spreads flips uniformly across the frames an anomaly spans, which does not cover an attacker that concentrates its weight on a few frames. Our empirical defense results instantiate the \textbf{frame-blind} bound. For \textbf{frame-observing} adversaries, the load-bearing quantity is the stratified robustness $\eta_{w_1,w_0}$ of Theorem~\ref{thm:obs}, which we have not measured. Corollary~\ref{cor:stratenergy} explains why we expect it to be small only up to about 53 flips per frame at $d_{\texttt{adv}|\texttt{frame}}=40$. Our guarantees bound information weight, while the attacks we evaluate are found under $L_\infty$ budgets and can use thousands of low-order flips. Scattering dilutes these flips, but the ones that land in other channels' slots corrupt those channels' telemetry, and we did not run their detectors. A magnitude check on the reconstructed telemetry would flag such corruption.

The gap between our \textbf{frame-blind} results and \textbf{frame-observing} adversaries comes entirely from the systematic code, which transmits $O=\pi_t\cdot m_{\texttt{in},t}$ in the clear and, by Lemma~\ref{lem:strat}, reveals the stratum. We believe a small change to AMRCC closes this gap. The transmitter would instead encode $m_t=\pi_t\cdot m_{\texttt{in},t}\oplus k_t$, where $k_t\in\mathbb{F}_2^k$ is a mask drawn from the ChaCha20 blocks each frame currently leaves unused (from block $8,192t+4,050$ onward), so that it is domain-separated from the shuffle's keystream by position, and the receiver would unmask before applying $\pi_t^{-1}$. In the ideal-permutation world, $k_t$ is uniform and independent of $\pi_t$, meaning that $m_t$ is uniform and independent of $\pi_t$, even when conditioned on $m_{\texttt{in},t}$. Because the parity bits are a deterministic function of $m_t$, the entire codeword $c_t$ then carries no information about $\pi_t$. Thus, any $\delta_\texttt{info}$ an observing adversary chooses is independent of $\pi_t$, the receiver sees $m_{\texttt{in},t}\oplus\pi_t^{-1}\cdot\delta_\texttt{info}$, and Lemma~\ref{lem:sphere} applies in place of Lemma~\ref{lem:strat}. In other words, the bound of Theorem~\ref{thm:obs} should reduce to its \textbf{frame-blind} form, with $\eta_{w_1,w_0}$ replaced by $\eta_{w_1+w_0}$, and neither Corollary~\ref{cor:stratenergy} nor the within-frame recovery analysis of Section~\ref{sec:dither} would be needed. The two components also cover each other's weaknesses, as masking alone is bit-malleable (as with AES-CTR in Section~\ref{sec:amrcc}), and the permutation alone leaks the stratum. Furthermore, the mask would provide confidentiality, which AMRCC currently does not claim, at a cost of $k=32,400$ additional keystream bits (64 ChaCha20 blocks) per frame, about 1.6\% of the $(k-1)L$ bits the shuffle already consumes. We leave the formal proof, which requires the mask and permutation to be jointly pseudorandom (which we expect follows from domain separation under the same PRF assumption), and an empirical evaluation of the masked variant to future work.

Several experiments are intentionally narrow to support certain claims. We adversarially trained only D-1 and M-3 and did not re-measure pooled detection afterwards. The federated experiment uses one channel and 20 rounds. It trains on slices of D-16's test stream, which contains its labeled anomaly, and measures recall on the same stream. It also assumes that each gradient's range arrives intact, and it fixes $w=100$. The PRG ladder uses 800-bit frames and a mock detector. The BP experiments use the short code, LDPC decode times are assumed rather than measured, and the uplink model is synthetic. The dithering experiments use non-subtractive dither and check detection on only two channels.

\section{Conclusion}

Although error codes and machine learning are established, mature technologies, it is important to consider what happens in terms of security when they are used together. No matter how intuitive it may seem, a syndrome check gives no protection against adversarial ML attacks. The code's public structure tells an adversary exactly how to make any perturbation pass it, and adding a secret linear check does not change this. Our contributions can be summarized as:

\begin{enumerate}
    \item The NullSpace attack, a PGD variant whose perturbations pass syndrome verification, which evades the reproduced SMAP/MSL watchdog on all 23 attackable channels under a bit budget.
    \item A proof that any static linear integrity check with observable syndromes can be recovered from polynomially many queries, and a demonstration that a stacked secret check is bypassed at the cost of only magnitude-visible collateral.
    \item AMRCC, a keyed permutation between quantization and encoding that needs no codec changes, with security reducing to the detector's robustness to random bit flips (stratified, for \textbf{frame-observing adversaries}) and to PRF indistinguishability.
    \item A Hamming-weight certified robustness theorem and a hybrid-dimension energy identity, with a stratified extension for adversaries that observe the frame.
    \item An extension to federated learning, including a bound showing that keyed permutation keeps the coordinate median within the honest range past $B<M/2$ attacked links except with small probability (about $10^{-40}$ in our setting), confirmed in simulation at $B=M/2$.
\end{enumerate}

Empirically, AMRCC cut frame-blind success from 100\% to below 5\% on 46 of 50 cells with no measurable link overhead. Its protection is only limited by the detector's robustness to random bit flips, which adversarial training restored on D-1, the anomaly where it was poorest.

Future work includes proving and evaluating the masked variant of AMRCC described in our limitations, measuring the stratified robustness $\eta_{w_1,w_0}$ that governs \textbf{frame-observing adversaries}, the robustness to attacks concentrated on a few frames, tightening the FedAvg bound, extending the analysis to multi-output detectors, closing the gap to a Cohen-style pointwise certificate by averaging $f$ over several independently keyed frames, a McEliece-style AMRCC that also hides the code, a post-quantum analysis, and a hardware deployment on FPGAs or SoCs with a long-frame decoder.

As AI and space technologies continue to grow, it is crucial to consider how seemingly disconnected systems that may be established and secure on their own, introduce vulnerabilities when composed with each other. 

\begin{credits}
\subsubsection{\ackname} \href{https://claude.ai}{claude.ai} was used to assist the creation and debugging of several parts of our codebase. To promote originality, the LLM was prompted with specific goals, and the outputs were manually verified by the author before being used. Furthermore, \href{https://claude.ai}{claude.ai} was used to proofread and edit several sections of the paper. We assume full responsibility for the accuracy of the AI generated content.

We would like to thank Professors Noah Apthorpe and David Perkins for their support and feedback on the project. We would also like to thank Tolga Dincer and Kyriakos Tsoukalas for their support with High Performance Computing (HPC) resources on the Colgate Supercomputer~\cite{colgate_supercomputer}.

\subsubsection{\discintname} The author reports no potential conflicts of interest with this work.
\end{credits}

\bibliographystyle{splncs04}
\bibliography{bibs}

\end{document}